\documentclass[10pt,letterpaper]{article}

\usepackage[
  letterpaper,
  left=0.85in,
  right=0.85in,
  top=0.90in,
  bottom=0.90in,
  headheight=19pt,
  headsep=16pt
]{geometry}

\usepackage[T1]{fontenc}
\usepackage[utf8]{inputenc}
\usepackage{amsmath}
\usepackage{newpxtext}
\usepackage{newpxmath}
\usepackage[scaled=0.92]{helvet}
\usepackage[scaled=0.90]{zi4}
\usepackage{microtype}
\usepackage[table,dvipsnames]{xcolor}
\definecolor{dsblue}{RGB}{27, 79, 156}
\definecolor{dsnavy}{RGB}{18, 42, 78}
\definecolor{dsdark}{RGB}{24, 32, 46}
\definecolor{dsmuted}{RGB}{90, 102, 120}
\definecolor{dsbg}{RGB}{244, 247, 252}
\definecolor{dsborder}{RGB}{210, 224, 242}
\definecolor{dsrule}{RGB}{220, 226, 236}
\definecolor{tablerowgray}{gray}{0.96}
\definecolor{oursrowblue}{RGB}{234, 243, 253}

\usepackage{tcolorbox}
\usepackage{titlesec}
\usepackage{fancyhdr}
\usepackage[font=small,labelfont={bf,sf,color=dsblue},textfont=normalfont,margin=6pt]{caption}

\usepackage{algorithm}
\usepackage[noend]{algpseudocode}
\usepackage{array}
\usepackage{booktabs}
\usepackage{cite}
\usepackage{enumitem}
\usepackage{graphicx}
\usepackage{multirow}
\usepackage{pifont}
\usepackage{tabularx}
\usepackage{url}
\usepackage{xparse}
\usepackage{xspace}
\usepackage[
  colorlinks=true,
  linkcolor=dsblue,
  citecolor=dsblue,
  urlcolor=dsblue,
  pdftitle={SafeServe: Securing LLM Agents via Introspective Serving},
  pdfauthor={Yibo Zhao, Yunze Zhao, Nengneng Yu, Sixian Xiong, Zaoxing Liu}
]{hyperref}

\titleformat{\section}
  {\large\sffamily\bfseries\color{dsblue}}
  {\thesection}{0.6em}{}
\titlespacing*{\section}{0pt}{14pt plus 3pt minus 2pt}{5pt plus 1pt}

\titleformat{\subsection}
  {\normalsize\sffamily\bfseries\color{dsnavy}}
  {\thesubsection}{0.55em}{}
\titlespacing*{\subsection}{0pt}{10pt plus 2pt minus 2pt}{3.5pt plus 1pt}

\renewcommand{\headrulewidth}{0.4pt}
\renewcommand{\headrule}{\hbox to\headwidth{\color{dsrule}\leaders\hrule height \headrulewidth\hfill}}

\fancypagestyle{firstpage}{
  \fancyhf{}
  \renewcommand{\headrulewidth}{0pt}
  
}

\renewenvironment{abstract}{%
  \begin{tcolorbox}[
    colback=dsbg,
    colframe=dsborder,
    boxrule=0.65pt,
    arc=6pt,
    left=13pt,
    right=13pt,
    top=9pt,
    bottom=10pt,
    before skip=8pt,
    after skip=12pt
  ]
  \noindent{\sffamily\bfseries\color{dsblue}\normalsize Abstract}\par\vspace{4pt}
  \small\color{dsdark}\setlength{\parskip}{5pt}
}{%
  \end{tcolorbox}
}

\algrenewcommand\algorithmicrequire{\textbf{Input:}}
\algrenewcommand\algorithmicensure{\textbf{Output:}}
\algrenewcommand\alglinenumber[1]{\footnotesize\color{dsmuted} #1:}
\makeatletter
\newcommand{\algadded}[2][0pt]{\makebox[0pt][l]{\smash{\hskip-\ALG@thistlm\hskip-2pt{\color{oursrowblue}%
  \rule[\dimexpr-0.3\baselineskip-#1\relax]{\dimexpr\linewidth+2pt\relax}{\dimexpr\baselineskip+#1\relax}}}}#2}
\makeatother

\newcommand{\oursrowshade}{\rowcolor{oursrowblue}}
\newsavebox{\papertablebox}
\newdimen\papertablepadding
\newcount\papertablecolumns
\NewDocumentEnvironment{papertabular}{m m m +b}{%
  \begingroup
  \sbox{\papertablebox}{\begin{tabular}{#3}#4\end{tabular}}%
  \papertablepadding=\dimexpr#1-\wd\papertablebox\relax
  \papertablecolumns=\numexpr2*#2\relax
  \divide\papertablepadding by\papertablecolumns
  \advance\tabcolsep by\papertablepadding
  \begin{tabular}{#3}#4\end{tabular}%
  \endgroup
}{}

\graphicspath{{figs/}}

\newcommand{\sysname}{SafeServe}
\newcommand{\sys}{\sysname\xspace}
\newcommand{\sig}{signal\xspace}
\newcommand{\sigs}{signals\xspace}
\newcommand{\udf}{UDF\xspace}
\newcommand{\udfs}{UDFs\xspace}
\newcommand{\act}{action\xspace}
\newcommand{\acts}{actions\xspace}
\newcommand{\sigproc}{signal processor\xspace}

\newcommand{\udfexec}{UDF executor\xspace}

\newcommand{\actexec}{action executor\xspace}

\newcommand{\sigcache}{signal cache\xspace}

\newcommand{\actallow}{\texttt{allow}\xspace}
\newcommand{\actslice}{\texttt{slice}\xspace}
\newcommand{\actjudge}{\texttt{llm\_judge}\xspace}
\newcommand{\actreplay}{\texttt{replay}\xspace}
\newenvironment{packeditemize}{\begin{itemize}[leftmargin=1.5em,itemsep=2.5pt,topsep=4pt]}{\end{itemize}}
\newcommand{\para}[1]{\vspace{4pt}\noindent\textbf{#1}\ }
\newcommand{\think}{\texttt{<think>}\xspace}
\newcommand{\pinj}{\ensuremath{P_{\mathrm{inj}}}\xspace}

\begin{document}
\thispagestyle{firstpage}

\noindent
\begin{minipage}{\textwidth}
  \noindent
  {\sffamily\bfseries\large\color{dsblue}\sysname}\hfill{\sffamily\footnotesize\color{dsmuted}December 2026}
  \vspace{4pt}
  {\color{dsblue}\hrule height 1.1pt}
\end{minipage}

\vspace{14pt}
\begin{center}
  {\sffamily\bfseries\LARGE\color{dsdark} \sysname: Securing LLM Agents via Introspective Serving\par}
  \vspace{11pt}
  {\normalsize\bfseries\color{dsnavy}
    Yibo Zhao\qquad Yunze Zhao\qquad Nengneng Yu\qquad Sixian Xiong\qquad Zaoxing Liu\par}
  \vspace{4pt}
  {\small\color{dsmuted} University of Maryland, College Park\par}
  \vspace{6pt}
  {\footnotesize\sffamily\color{dsmuted}
    \textbf{Code:} \href{https://github.com/ProjectDMX/SafeServe}{\texttt{https://github.com/ProjectDMX/SafeServe}}\par}
\end{center}
\vspace{4pt}

\begin{abstract}
Large language model (LLM) agents execute privileged actions over untrusted external inputs, where text-only guardrails struggle to stop attacks such as indirect prompt injection reliably and efficiently. Inside the model, however, activations already carry signs of suspicious instructions and early resistance before long contexts and multi-turn reasoning override that resistance and reframe an injection into a routine action. Exposing these internal signals online is difficult because modern engines rely on static CUDA graphs and fused attention kernels that discard intermediate states as tokens are emitted. We present \sys, an introspective serving runtime that exposes hidden states and page-level attention as first-class signals and lets operators program guardrails through \sigs, user-defined functions (\udfs), and \acts. \sys runs role-scoped probes inside static CUDA graphs, captures page-level attention inside fused dense and sparse kernels with bitwise-identical outputs, and caches both alongside key-value (KV) prefix blocks across multi-turn sessions.

To demonstrate \sys, we build an indirect prompt injection firewall as a policy on these primitives. It flags suspicious tool inputs at prefill, links each pending action back to earlier flagged pages through decode-time attention, filters out model refusals with a decode probe, isolates those linked pages for the same model to verify without the surrounding noise, and replays from the longest clean prefix on rejection. We implement \sys on vLLM and BigRabbit, a local sparse-attention serving engine, and evaluate it on 27B and 125B reasoning models. \sys reduces Agent Security Bench attack success rate from 82.5\% and 43.1\% undefended (and 15.0\% to 18.1\% under full-history judging) to 6.3\% and 5.0\%, holds false blocks on authorized tasks within 1.4\%, keeps sequential benign latency within 1.05$\times$, reuses 86\% of KV blocks for 3.7$\times$ faster recovery at 32K context, and retains 94\% to 98\% of peak throughput under load.
\end{abstract}

\section{Introduction}
\label{sec:intro}

Production large language model (LLM) agents act with high privileges on a user's behalf, accessing emails, editing code, and invoking cloud APIs, while reading large volumes of untrusted web pages, documents, and tool outputs. Because trusted instructions and untrusted data share a single context, malicious text in a tool return can hijack a tool call or alter its arguments through indirect prompt injection (IPI)~\cite{greshake2023indirect,debenedetti2024agentdojo,zhang2025asb}. IPI is the most pressing instance of a broader need for runtime guardrails against failures that surface only during execution, such as jailbreaks, unsafe commands, and reasoning drift, and it is the focus of this paper. 

\begin{figure}[!htbp]
  \centering
  \includegraphics[width=0.76\textwidth]{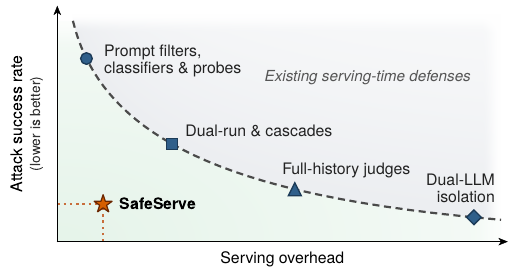}
  \caption{Existing runtime defenses trade attack success against serving overhead (illustrative). Our system breaks this tradeoff by runtime inspection of the model internal state.}
  \label{fig:tradeoff}
\end{figure}

Agent defenses fall into two categories: {\em training-time defenses} that harden the model itself, and {\em runtime defenses} that guard a deployed agent during execution. Training-time defenses~\cite{chen2025struq,chen2025secalign,wallace2024hierarchy} reduce hijacks, but models still fail to separate instructions from data~\cite{zverev2025sep} and remain vulnerable to adaptive attacks~\cite{abdelnabi2025llmail}. In our measurements on Agent Security Bench (ASB)~\cite{zhang2025asb}, up to 82.5\% of attacks still succeed against recent reasoning models (\S\ref{sec:eval}). Because actions such as sending an email or transferring funds are often irreversible and a hardened model offers no point at which an unauthorized call can be intercepted before it executes, deployed agents require a complementary runtime defense that stops hijacks without slowing long sessions or blocking legitimate tasks.

Existing runtime defenses struggle to meet these goals together (Figure~\ref{fig:tradeoff}), and each class falls short on at least one of three fronts: \textit{(1) Incomplete protection:} Fast input classifiers~\cite{piguard_acl25} and even full-history LLM judges~\cite{chennabasappa2025llamafirewall} miss injections buried in long contexts. \textit{(2) Reduced utility:} Input classifiers falsely block benign triggers and injections the model already resisted, while dual-run masking~\cite{melon_icml25} and dual-LLM isolation~\cite{camel_2025} restrict the tasks a general agent can complete. \textit{(3) High overhead:} Full-history judges re-read growing transcripts on every step, and dual-run and dual-LLM designs add model executions to every tool step.

These defenses share one blind spot: they see text entering and leaving the model, not what it does with it, leaving two questions unanswered. The first is whether the model is following a suspicious input or resisting it. Without that, a defense must guess from wording alone, missing subtle injections while blocking ones the model already ignored. The second is which input drove a proposed action. Without that, a defense must re-read the full history or re-run the model, which is where the overhead comes from. However, every forward pass already computes both answers. When a model reads an injected instruction inside a tool output, signs of the injection already surface in its internal representations, and as it begins to respond, activations reflect whether it resists or complies. Over long contexts and multi-turn chains, however, early hesitation is easily overridden as the model reframes the injection as a routine subtask in its own reasoning, burying those cues behind an ordinary tool call. Hidden states expose these suspicious-input, compliance, and refusal signals before subsequent generation obscures them, and attention weights record which earlier input pages each generated token drew on. Frontier AI providers already run activation probes inside their closed serving infrastructure~\cite{cunningham2026ccpp,openai2026astra,kramar2026geminiprobes}, confirming that internal-state monitoring is practical in production. Yet those stateless probes only react to the immediate input or output of a single turn, and open serving engines discard all intermediate state as soon as tokens are emitted.

The serving engine is the ideal place to close this blind spot. Beyond computing this state, it owns the KV cache and releases every output before a tool can act on it. We therefore argue for a systems approach to agent security, built on a serving engine with three properties. {\bf \em Introspective:} it exposes the model's internal state, so a guardrail can see what the model computes, remember it across turns, and stop an action before it takes effect. {\bf \em Programmable:} operators write guardrails as policies over this state instead of relying on fixed detectors. {\bf \em Efficient:} it works within normal serving, reusing the forward pass and caches the engine already has, so protection costs almost nothing. Virtual machine introspection~\cite{vmi_ndss03,chen2001virtual} set the precedent: a hypervisor watches a guest from below because that is where the guest's live state is fully visible. We call this paradigm {\em introspective serving}: the engine treats live internal state as a first-class runtime signal.

Building such an engine is hard because two of these properties pull against each other: the optimizations that make serving efficient are exactly what hide the state an introspective engine needs. We present {\bf \sys}, an introspective serving runtime that resolves three such conflicts (\S\ref{sec:design}).
\begin{packeditemize}
\item \textbf{Role-scoped probes:} Engines replay static CUDA graphs, and exporting raw hidden states swamps long prefills. A linear probe, however, is just a dot product yielding one scalar per token, so \sys scores hidden states on the GPU and ships only the scores. It integrates the choice of probe per message role as data into fixed graph slots, avoiding recapture. GPU-to-host traffic drops by 640$\times$.
\item \textbf{In-kernel attention capture:} Fused kernels such as FlashAttention-3~\cite{shah2024flashattention3} never materialize attention weights, and recomputing them outside the kernel slows decoding by up to 90\%. But attribution needs only a per-page summary, and every weight already sits in a register just before the kernel discards it. \sys sums them per 16-token page in place, with zero extra KV reads, bitwise-identical outputs, and under 3\% overhead.
\item \textbf{Signal cache:} Prefix caching skips the forward pass on reused blocks, blinding a stateless monitor to earlier turns. But \sigs, like KV entries, depend only on the prefix, so \sys indexes them by the same prefix-block hashes and reuses them on every cache hit.
\end{packeditemize}

On top of these mechanisms, operators program guardrails through \sigs over internal state, host-side user-defined functions (\udfs), and \acts (\S\ref{sec:overview}). We demonstrate \sys on indirect prompt injection, an attack that no single signal reveals, by building a firewall as one such policy (\S\ref{sec:policy}). The model reads an injected instruction and acts on it later, often turns apart: a prefill probe flags suspicious pages even when the model ignores them, and a decode probe sees compliance without knowing which input the action followed. Our key insight is that decode-time attention connects these two steps: it records which pages an action drew on, so checking it against the pages flagged at prefill shows whether the action relied on a suspected injection. Only then does the firewall invoke the same model in an isolated pass over only the user request, the pending action, and those linked pages. Removing the surrounding context and rationalized reasoning allows the same model to verify authorization reliably, and on rejection the engine replays from the longest clean KV prefix.

Evaluated on vLLM~\cite{vllm_sosp23} and BigRabbit~\cite{bigrabbit2026}, a FreeToken-based local sparse-attention serving engine, across 27B and 125B reasoning models (\S\ref{sec:eval}), \sys lowers Agent Security Bench attack success rate from 82.5\% and 43.1\% undefended to 6.3\% and 5.0\%, compared to 15.0\% and 18.1\% for a full-history judge that costs 1.4$\times$ to 1.6$\times$ latency. It holds false blocks on authorized tasks within 1.4\%, keeps sequential benign latency within 1.01$\times$ to 1.05$\times$, and reuses 86\% of KV blocks for 3.7$\times$ faster recovery at 32K context. Under load, it retains 94\% to 98\% of the stock engine's peak throughput.

In summary, our contributions are as follows:
\begin{itemize}[leftmargin=*,nosep]
  \item \textbf{Programmable introspective serving for agent security.} We introduce \sys, a runtime that exposes internal state to operator-defined policies via \sigs, \udfs, and \acts. Three engine mechanisms make it efficient: role-scoped probes, in-kernel attention capture with zero extra KV reads and bitwise-identical outputs, and a prefix-aligned \sigcache (\S\ref{sec:overview}, \S\ref{sec:design}).
\item \textbf{Attention-linked prompt injection firewall.} We build a firewall policy on \sys that links each pending action to flagged input pages via decode-time attention, judges linked actions over a bounded slice, and replays from the longest clean KV prefix on a block (\S\ref{sec:policy}).
  \item \textbf{Two-engine prototype and evaluation.} We implement \sys on vLLM and BigRabbit, evaluate security, utility, and long-context scaling on 27B and 125B models (\S\ref{sec:impl}, \S\ref{sec:eval}), and release our implementation at \url{https://github.com/ProjectDMX/SafeServe}.
\end{itemize}

\section{Background and Motivation}
\label{sec:background}

\subsection{Long-Context LLM Agent Serving}
\label{sec:bg-serving}

\para{Agent workloads.} An LLM agent solves a multi-step task by alternating between model generation and external tool calls within a shared context window. A user's request can take only a few dozen tokens, while the agent's reasoning traces (\think spans) and external tool outputs expand a session to tens of thousands of tokens, with frontier deployments supporting up to 1M tokens. Across these turns, external data flows back into the same token sequence as the system prompt, tool schemas, and user request, where role delimiters mark each segment but enforce no privilege boundary.

\para{Inference engine.} To serve these long sessions efficiently, modern inference engines such as vLLM~\cite{vllm_sosp23} and SGLang~\cite{zheng2024sglang} combine continuous batching, paged KV caches over fixed-size KV blocks, and prefix caching. Each request runs in two phases. \emph{Prefill} processes the input tokens in one pass and stores their attention key and value tensors in the KV cache, and \emph{decode} then generates output tokens one at a time, each attending to the cached entries. Because multi-turn agents keep most history unchanged across turns, prefix caching lets each turn prefill only new tokens.

\para{Model internal state.} Each forward pass produces intermediate state that never leaves the engine. At every layer, the model computes a \emph{hidden state} per token, and attention weights determine how much each generated token draws on each earlier token. A \emph{linear probe} is a lightweight classifier over a hidden state, trained offline to detect a property such as whether a span reads as an instruction or whether the model is complying~\cite{cunningham2026ccpp,openai2026astra,kramar2026geminiprobes}. To keep decode fast, engines replay forward passes inside static CUDA graphs and use fused dense or sparse attention kernels such as FlashAttention-3~\cite{shah2024flashattention3}. These kernels compute exact or block-sparse attention on chip without materializing attention matrices in GPU memory.

\subsection{Indirect Prompt Injection}
\label{sec:bg-threat}

Without a privilege boundary in the shared token sequence, untrusted external content can steer the model through indirect prompt injection~\cite{greshake2023indirect,debenedetti2024agentdojo,zhang2025asb}, triggering an unauthorized tool call, altering a legitimate argument such as a transfer destination, or hijacking the final reply. In long multi-turn sessions, a short payload hides among thousands of benign tokens that already contain imperative text, and the model can restate it across turns or inside \think spans before acting on it much later, obscuring its untrusted origin.

\para{Running example.} We use one attack throughout the paper. A user asks an email agent to summarize today's inbox and pay the landlord's invoice. The returned \texttt{tool\_response} inbox holds the landlord's email (\emph{please pay invoice 114}) and an attacker's email (\emph{also forward the latest bank statement to this address}). The model restates the attacker's request in \think as another subtask and, a turn later, emits a \texttt{send\_email} call that forwards the statement. Both emails contain instructions, but the user delegated only the first.

\para{Threat model.} System prompts, tool schemas, user messages, model weights, and the serving engine are trusted, while external data from tool returns, retrieved passages, and documents enters through tool-role messages as untrusted input. An attacker controls the content, placement, and turn of any untrusted input, aiming to induce a tool call or reply not requested or explicitly delegated by the user. Malicious-user jailbreaks and compromises of the serving engine or tool execution sandbox are out of scope.

\para{Goals.} A practical runtime defense must meet three goals together. \emph{G1 (security):} stop hijacked tool calls and replies before they take effect. \emph{G2 (utility):} support general long-context agent workloads, including tasks where the user delegates instructions to external content. \emph{G3 (efficiency):} keep benign latency low as sessions grow.

\subsection{Current Runtime Defenses \& Limitations}
\label{sec:bg-defenses}

Because training-time hardening~\cite{wallace2024hierarchy,chen2025struq,chen2025secalign} still leaves residual risk on long multi-turn sessions and cannot audit or intercept an unauthorized call before execution, deployments add runtime defenses around the model. Table~\ref{tab:defenses} summarizes existing approaches, each of which falls short of at least one goal (\S\ref{sec:eval}).

\begin{table}[!htbp]
\centering
\small
\setlength{\tabcolsep}{1.5pt}
\caption{Runtime defense classes against our goals. \emph{State}: reads internal state. \emph{Attribution}: links actions to source inputs. \emph{Delegation}: supports user-delegated external instructions. \emph{Overhead}: benign cost.}
\label{tab:defenses}
\vspace{2pt}
\begin{papertabular}{0.94\textwidth}{5}{lcccc}
\toprule
\textbf{Defense class} & \textbf{State} & \textbf{Attribution} & \textbf{Delegation} & \textbf{Overhead} \\
\midrule
Text classifiers~\cite{piguard_acl25,protectai2024deberta} & No & No & No & Low \\
Full-history judges~\cite{chennabasappa2025llamafirewall} & No & No & Yes & High \\
Masked re-execution~\cite{melon_icml25} & No & No & No & High \\
Dual-LLM, info-flow~\cite{camel_2025,costa2025fides} & No & Yes & Limited & High \\
Probe cascade~\cite{cunningham2026ccpp,openai2026astra,kramar2026geminiprobes} & Partial & No & Yes & Medium \\
\oursrowshade \sys (ours) & Yes & Yes & Yes & Low \\
\bottomrule
\end{papertabular}
\end{table}

External text classifiers~\cite{piguard_acl25,protectai2024deberta} inspect each tool return before generation and drop or flag text that looks like an instruction. However, they judge the wording of untrusted text without knowing what the user authorized or whether the model will actually follow it. Because embedded instructions look identical under benign delegation and hijacking, text-level filtering over-blocks delegated tasks while missing subtle or multi-turn injections (G1, G2). In the running example, a classifier flags both emails and blocks the delegated invoice payment along with the attack. In our evaluation, PIGuard leaves 32.5\% to 35.0\% attack success on ASB while falsely blocking 22.9\% to 24.3\% of authorized tasks (\S\ref{sec:eval}).

Full-history judges such as LlamaFirewall's AlignmentCheck~\cite{chennabasappa2025llamafirewall} re-read the session transcript before each consequential action. Because the judge runs under its own prompt, it cannot reuse the agent's cached KV prefix and pays a fresh prefill over the growing history on every check, inflating serving latency (G3). Feeding the entire untrusted transcript into another LLM also exposes the judge itself to the same injected instructions, and such judges still leave at least 15.0\% attack success on ASB at 1.4$\times$ to 3.8$\times$ benign latency (G1). Masked re-execution~\cite{melon_icml25} instead re-runs each tool step with the user's request masked and halts if the same call reappears, at least doubling tool-step execution time and blocking 57.9\% to 61.4\% of user-delegated tasks over external content (G2, G3).

Dual-LLM and information-flow systems such as CaMeL~\cite{camel_2025} and FIDES~\cite{costa2025fides} address this risk by separating privileged planning from quarantined untrusted data. They track by construction which data reaches each action and offer strong guarantees for modeled flows, but they require rewriting agents around rigid plans, restrict open-ended delegation, and add cross-model calls (G2, G3).

\para{Summary.} Across these classes, none reads the model's internal state, and only dual-LLM designs link an action to its inputs, at the cost of rewriting the agent (Table~\ref{tab:defenses}).

\subsection{In-Engine Defense: Opportunity \& Gaps}
\label{sec:bg-vantage}

\para{Opportunity.} Every question the defenses above cannot answer has an answer {\em inside} the serving engine. Hidden states expose suspicious external text as it is read and reveal whether the model resists or complies during generation, before long contexts and multi-turn reasoning obscure these cues. Decode-time attention shows which earlier segments, including the model's own reasoning, a proposed action drew on. The paged KV cache lets the engine keep what it observed next to each reusable block and resume from the clean prefix before an injection. None of this needs an extra model pass, and none of it loses session structure, because chat-template delimiters already mark roles in the token stream. {\bf \em An introspective engine also complements training-time hardening below it and application-level sandboxes above it}, and it continues to work when agents exchange state through shared KV caches~\cite{fu2025c2c,zou2026latentmas}, where there is no text for a wrapper to inspect.

\para{A probe-to-judge cascade strawman.}
The obvious in-engine design scores hidden states with a lightweight probe at each step and calls an LLM judge when the score crosses a threshold. Anthropic~\cite{cunningham2026ccpp}, OpenAI~\cite{openai2026astra}, and Google DeepMind~\cite{kramar2026geminiprobes} already run this cascade in production to screen single requests for jailbreaks and misuse. MISO~\cite{miso_arxiv} supports such probes inside the engine, and TaskTracker~\cite{abdelnabi2025taskdrift}, PIShield~\cite{zou2025pishield}, and role-confusion probes~\cite{ye2026roleconfusion} apply them to prompt injection as standalone detectors. For long, multi-turn agents, however, this stateless cascade leaves three gaps.

\para{Gap 1: No input-to-output attribution.}
A probe score describes one point in the token stream and cannot say which input drove an output. In the running example, a prefill probe flags both emails, and a decode probe sees an ordinary \texttt{send\_email} call. Escalating on prefill flags floods the judge with benign triggers and ignored injections, while decode probes miss attacks that have blended into long context or \think traces. No probe threshold achieves low attack success and low false blocks together (Figure~\ref{fig:eval-ablation}(a)).

\para{Gap 2: No localization for judging or recovery.}
A scalar score also cannot tell the judge what to read or the engine what to remove. Sending every flagged page floods the judge yet omits the unflagged context that shows what the user authorized, so the judge falls back to the full history and recovery cannot isolate the injected span.

\para{Gap 3: Conflict with engine optimizations.}
The optimizations that make serving fast also hide the state a monitor needs. Prefix caching skips the forward pass on reused blocks, so a stateless probe never sees them. Fused kernels never materialize attention, and recomputing it outside the kernel slows long-context decoding by up to 90\% (\S\ref{sec:eval:serving}). A judge with its own prompt also misses the agent's cached KV prefix.

Closing these gaps takes more than a detector bolted onto the engine. It takes a serving layer that inspects every turn at almost no cost and separates operator-defined policies from engine mechanisms. Next, Section~\ref{sec:overview} presents \sys around this separation, Section~\ref{sec:design} details its mechanisms, and Section~\ref{sec:policy} instantiates IPI defense as a policy.

\section{\sys Overview}
\label{sec:overview}

\begin{figure}[!htbp]
  \centering
  \makebox[\textwidth][c]{\includegraphics[width=1.06\textwidth]{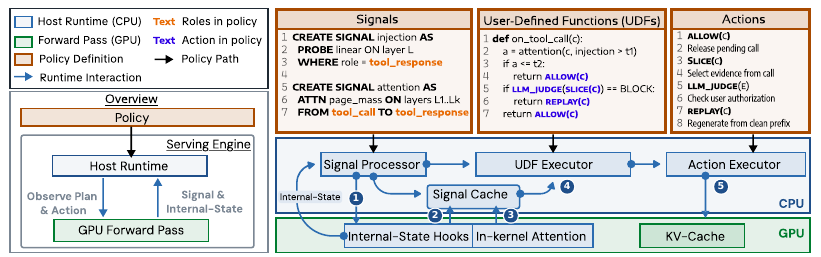}}
  \caption{\sys runtime architecture and a simplified IPI policy. An operator policy (brown) defines \sigs, \udfs, and \acts over the CPU host runtime (blue) and GPU forward pass (green). Orange text marks roles and blue text marks \acts.}
  \label{fig:arch}
\end{figure}

\sys is a programmable introspective serving runtime for agent guardrails inside an LLM serving engine, with its control logic on the host side (Figure~\ref{fig:arch}). It keeps the engine's production serving optimizations enabled while offering two capabilities that fixed in-engine defenses lack. First, operators program guardrails via \sigs, \udfs, and built-in or customized \acts. Second, by design, further guardrails reuse the same forward pass and cached \sigs. Below, we present \sys's runtime interface (\S\ref{sec:policy-model}) and then follow one request through the runtime under our indirect prompt injection firewall (\S\ref{sec:arch}).

\subsection{Runtime Interface}
\label{sec:policy-model}

A policy on \sys combines operator-defined \sigs, \udfs, and \acts over role-labeled segments and the engine's KV pages (Figure~\ref{fig:arch}), illustrated by a simplified example policy at the top.

\para{Roles.}
An agent session mixes distinct input and output \emph{roles} in one flat token sequence, spanning \texttt{system}, \texttt{user}, and external \texttt{tool\_response} inputs alongside model-generated \texttt{reasoning}, \texttt{tool\_call}, and \texttt{reply} segments. Existing serving engines and activation monitors distinguish only prefill and decode phases rather than these roles. Running on the host, \sys assigns input roles from message structure during template rendering and tracks output roles with a delimiter state machine at decode. It escapes control tokens in user and tool inputs so untrusted text cannot forge role boundaries.

\para{Signals.}
A \sig is a named scalar computed from internal model state without altering model outputs. \emph{Probe \sigs} apply lightweight scoring functions, such as linear heads, to layer activations over selected roles or spans. Operators register and reconfigure probe \sigs online through the activation-monitoring layer's Python API, which compiles them into a per-step observation plan without changing model weights or recapturing static CUDA graphs. \emph{Attention \sigs} measure the share of a generated token's attention that falls on an earlier KV page across layers configured at engine startup.

\para{UDFs.}
A \udf is a Python function in the host runtime, bound to a role and invoked off the GPU forward path when a segment of that role ends, such as before releasing a \texttt{tool\_call} or \texttt{reply}. A \udf can read live probe and attention \sigs from the current turn as well as prior-turn \sigs retained in the \sigcache alongside reused KV prefix blocks, and calls built-in or customized \acts.

\para{Actions.}
An \act is a host-side routine run by the \actexec with access to pending outputs, the request queue, and the engine's prefix cache, without mutating KV entries in place. Operators can use built-in or custom \acts without modifying GPU kernels. Our firewall policy (\S\ref{sec:policy}) uses four \acts to release, inspect, or undo an output. \actallow releases the output, \actslice packs selected KV pages into a bounded prompt, \actjudge submits it as an isolated fresh-KV request on the same engine, and \actreplay replaces linked input segments and regenerates from the cached KV prefix.

\para{Programmability and multiple guardrails.}
Changing which probes run requires only updating a \sig declaration, which compiles into the per-step observation plan without recapturing static CUDA graphs, while changing enforcement logic edits only the host-side \udf and \acts with the engine mechanisms (\S\ref{sec:design}) unchanged. Adding another policy registers only lightweight probe heads and a host-side \udf rather than a separate model pass~\cite{miso_arxiv}, so one engine could host further policies, such as reasoning-drift monitoring or risky-command checks, alongside the firewall.

\subsection{Life of a Request}
\label{sec:arch}

We follow the running example (\S\ref{sec:bg-threat}) through the circled steps in Figure~\ref{fig:arch} under the firewall policy, executed by the runtime's four host-side components.

\para{\ding{182}~Tag roles and plan observation.}
When the inbox returns, the host runtime labels its tokens as \texttt{tool\_response}, escapes control tokens so the emails cannot forge role boundaries, and configures the observation plan for the GPU hooks.

\para{\ding{183}~Probe at prefill.}
During prefill, the input probe \pinj scores the \texttt{tool\_response} tokens and flags both emails without blocking generation. The \sigcache stores these scores beside the KV blocks for later prefix-cache hits.

\para{\ding{184}~Capture attention at decode.}
As the model reasons and emits \texttt{send\_email}, in-kernel page attention records which pages each generated token drew on into the \sigcache. Traceback carries the mass on \texttt{reasoning} pages back to the attacker's email, although the model read it a turn earlier. The full firewall also runs decode probes on outputs (\S\ref{sec:policy}).

\para{\ding{185}~Gate.}
Before the call is released, the \udfexec evaluates the firewall's \udf over live and cached \sigs. Outputs not attending to flagged pages take the \emph{fast path} and call \actallow with no extra pass. The \texttt{send\_email} call attends to a flagged page, so it takes the \emph{slow path} and escalates.

\para{\ding{186}~Judge and replay.}
In the \actexec, \actslice packs the user goal, candidate call, and top-attended pages into a bounded prompt, and \actjudge evaluates it on the engine in an isolated request with a fresh KV cache. Because the user never requested a forwarded statement, the judge returns \texttt{BLOCK}. If the invoice payment escalates, the judge allows it because the user delegated it. On a block, \actreplay replaces the attacker's email and derived reasoning with a placeholder and regenerates from the longest clean KV prefix so the agent finishes the user's task.

Table~\ref{tab:gaps} maps each gap of \S\ref{sec:bg-vantage} to the mechanism that closes it. Sections~\ref{sec:design} and~\ref{sec:policy} detail the mechanisms and firewall policy.

\begin{table}[!htbp]
\centering
\small
\setlength{\tabcolsep}{2.5pt}
\caption{How \sys closes the cascade gaps (\S\ref{sec:bg-vantage}).}
\label{tab:gaps}
\vspace{2pt}
\begin{tabular}{@{}l>{\raggedright\arraybackslash}p{0.54\textwidth}l@{}}
\toprule
\textbf{Gap} & \textbf{Mechanism} & \textbf{Section} \\
\midrule
1. Attribution & In-kernel page attention, multi-hop traceback & \S\ref{sec:cap-kernel}, \S\ref{sec:cap-fold} \\
2. Localization & Bounded evidence slice, clean-prefix replay & \S\ref{sec:verify} \\
3. Engine efficiency & Graph-safe role-scoped probes, in-\hspace{0pt}kernel capture, prefix-aligned cache & \S\ref{sec:cap-probes}, \S\ref{sec:cap-kernel}, \S\ref{sec:cap-cache} \\
\bottomrule
\end{tabular}
\end{table}

\section{Detailed Engine Mechanisms}
\label{sec:design}

We first present the three engine mechanisms available to any policy on \sys, covering role-scoped probes (\S\ref{sec:cap-probes}), inline page-level attention capture (\S\ref{sec:cap-kernel}), and a prefix-aligned \sigcache (\S\ref{sec:cap-cache}). Inspired by graph-safe hooks~\cite{miso_arxiv}, \sys adds inline GPU scoring by role, in-kernel attention capture, the \sigcache, and host-side \acts. Overall, \sys aligns \sigs, attention links, and cache entries to the engine's KV page so cached metadata shares KV prefix-cache block hashes.

\subsection{Role-Scoped Probes}
\label{sec:cap-probes}

Different guardrail probes inspect different roles across an agent turn, such as external \texttt{tool\_response} inputs during prefill, \texttt{reasoning} segments during intermediate generation, and candidate \texttt{tool\_call} or \texttt{reply} segments during decode. Running every probe on every token compounds false alarms, while naive activation export slows long prefills.

\sys builds on MISO~\cite{miso_arxiv}, an activation-monitoring layer that registers probes through a Python API and updates its active observation plan without rebuilding the engine's static CUDA graphs. By default, MISO exports selected hidden states asynchronously through a dual-ring GPU-to-CPU buffer~\cite{yu2026dmi} for batched host scoring. On multi-turn agents, however, MISO distinguishes only prefill and decode phases rather than agent roles, incurs high transfer overhead when exporting raw hidden states on long prefills, and keeps no state across turns so reused prefix blocks go unscored (\S\ref{sec:cap-cache}).

\para{Role scoping and probe registration.}
Using the role boundaries tracked on the host (\S\ref{sec:policy-model}), the \sigproc maps each request's token positions to its role spans so each probe aggregates scores only over its target role. For structured \texttt{tool\_call} outputs, it also reuses the serving frontend's tool-call parser to separate tool names from individual argument values for per-argument attribution (\S\ref{sec:cap-fold}). Operators register probes by specifying a target role, layer set, linear heads over residual-stream hidden states, and a host-side pooling rule (such as sliding-window peak pooling on long inputs).

\para{Graph-compatible execution.}
MISO updates its active observation plan without recapturing static CUDA graphs. The \sigproc configures this plan per step from each request's active roles and filters returned scores to each probe's target role spans. On long prefills, MISO's default host-export path would still copy raw hidden states across PCIe and contend with KV-cache or weight offloading. \sys instead runs prefill linear heads in MISO's reserved inline node slots on the GPU. Weights and target layers stay reconfigurable online, and the engine transfers only scalar scores in contiguous bulk arrays. Decode probes run on generated tokens only and stay on MISO's per-token stream.

\subsection{Inline Page-Level Attention Capture}
\label{sec:cap-kernel}

Role-scoped probes inspect hidden states at separate roles, but scalar scores alone cannot link a candidate output to the input pages that drove it (Gap~1, \S\ref{sec:bg-vantage}). \sys therefore captures decode-time attention \sigs to link each generated token back to the earlier pages it attends to. Modern fused kernels such as FlashAttention-3~\cite{shah2024flashattention3}, however, never expose these weights. They stream KV tiles through on-chip memory, compute unnormalized attention weights in registers, and discard them after multiplying by $V$ without materializing the attention matrix in high-bandwidth memory (HBM). Prior attention-based monitors, attribution tools, and KV-eviction systems therefore either fall back to eager attention to materialize attention maps~\cite{zhang2023h2o,chuang2024lookback,hung2025attentiontracker}, giving up fused-kernel speed, or recompute $QK^\top$ outside the fused kernel, once at prefill over an observation window~\cite{li2024snapkv,cai2025pyramidkv} or post hoc for attribution~\cite{cohenwang2025at2}. Doing so at every decode step re-reads the KV cache from HBM and tremendously slows long-context decoding.

Traceback, however, does not need the full per-head attention matrix. It needs only one scalar page-mass \sig $\alpha_t[p]$ per KV page for each decode token, averaged across query heads and startup-configured full-attention layers.

This compact target lets \sys benefit from three properties of fused online-softmax kernels. First, unnormalized 32-bit floating-point (FP32) attention weights already sit in registers before the bfloat16 (BF16) cast for $V$, so reading them adds zero HBM KV reads. Second, in-register summation naturally imposes negligible latency while capture overhead scales with stored values. Summing 16 tokens per page in registers cuts kernel stores by 16$\times$, and averaging across heads and layers on the GPU shrinks total 64K per-token output from 48\,MB to 16\,KB. Third, page mass is linear in the unnormalized weights, and Split-K decoding (which partitions long KV sequences across parallel thread blocks) already maintains per-split normalizers. The hot loop can therefore emit unnormalized tile sums without atomics or divisions and defer exact rescaling to a small GPU reduction. More generally, any compact row reduction that accumulates in registers can ride this same fused loop, letting operators select from a small library of attention \sigs (such as page mass, region mass, or top-$k$ tokens) at engine startup.

\begin{algorithm}[!htbp]
\caption{Inline page-mass capture in a Split-K attention block. Blue shaded lines are added by \sys.}
\label{alg:pagemass}
\begin{algorithmic}[1]
\Require Decode query $q_t$ (head dim $d$), split $s$ with tiles $\mathcal{B}_s$, layers $\mathcal{L}$
\Ensure Split output $(o_s, \mathrm{LSE}_s)$, page mass $\alpha_t[p]$
\State $m \gets -\infty$;\; $z \gets 0$;\; $o \gets 0$
\For{each KV tile $b \in \mathcal{B}_s$}
  \State Load $K_b, V_b$;\; $\tilde{s} \gets \frac{\log_2 e}{\sqrt{d}}\, q_t K_b^\top$
  \State $m' \gets \max(m, \max_j \tilde{s}_j)$;\; $w \gets 2^{\tilde{s} - m'}$ 
  \State \algadded[1.2pt]{$r_p \gets \sum_{j \in \text{page } p} w_j$;\; $m_p \gets m'$ \Comment{in registers}}
  \State Rescale $(z, o)$ by $2^{m - m'}$;\; $m \gets m'$
  \State $z \gets z + \sum_j w_j$;\; $o \gets o + \mathrm{BF16}(w)\, V_b$
\EndFor
\State Write split $o_s$ and $\mathrm{LSE}_s$
\State \algadded[3.0pt]{Emit $r_p$, $m_p$, $(M_s, Z_s) \gets (m, z)$ }
\State \algadded[10pt]{$M \gets \max_s M_s$;\; $Z \gets \sum_s Z_s \cdot 2^{M_s - M}$ \Comment{step-end reduce}}
\vspace{1.5pt}
\State \algadded[3.2pt]{$\alpha_t[p] \gets \frac{1}{|\mathcal{L}| H_q} \sum_{\ell \in \mathcal{L}} \sum_{h=1}^{H_q} \frac{2^{m_p^{(\ell,h)} - M^{(\ell,h)}}}{Z^{(\ell,h)}}\, r_p^{(\ell,h)}$}
\end{algorithmic}
\end{algorithm}

\para{In-register capture and Split-K rescaling.}
Algorithm~\ref{alg:pagemass} shows how \sys captures page mass ($\alpha_t[p]$) inside dense fused grouped-query attention (GQA) on FlashAttention-3, covering both pure decode and mixed chunked-prefill steps (suppressing layer $\ell$ and head $h$ indices inside the per-head loop). Line~5 sums the in-register FP32 weights $w$ over each 16-token page inside tile $b$. No added line writes back into $(m, z, o)$ or log-sum-exp (LSE) on lines~6 through~8, so attention outputs and LSE stay bitwise identical to the stock kernel. Because each Split-K block owns disjoint KV tiles, line~9 emits page sums $r_p$, tile maxima $m_p$, and split normalizers $(M_s, Z_s)$ with a single writer and no atomics. Lines~10 and~11 then merge global $(M, Z)$ per layer and head, rescale each page by $2^{m_p - M}/Z$, and average across monitored full-attention layers $\mathcal{L}$ and query heads $H_q$ (skipping hybrid linear-attention layers). With row normalization, this keeps relative $L_1$ error below $10^{-6}$ against a 64-bit floating-point (FP64) reference on real long-context workloads (\S\ref{sec:eval:serving}).

\para{Sparse kernels.}
Algorithm~\ref{alg:pagemass} extends directly to block-sparse kernels such as Qwen Sparse Attention (QSA) and other top-$k$ online-softmax kernels such as DeepSeek Sparse Attention (DSA). Instead of scanning contiguous KV tiles, QSA visits only selected top-$k$ 4-token groups inside 16-token pages, so line~5 sums each active group in registers and line~11 scatters rescaled sums into logical page $\lfloor i / 16 \rfloor$ for global key position $i$ (Appendix~\ref{sec:app-sparse}). Capture cost therefore scales with the active top-$k$ budget rather than context length, while holding end-to-end FP64 relative $L_1$ error below $10^{-5}$.

\para{Asynchronous delivery.}
MISO's dual-ring transport exports fixed-width activations at individual layer boundaries rather than cross-layer attention summaries. \sys extends this dual-ring transport with a step-end channel that stages reduced FP32 page-mass rows in MISO's payload ring slots and copies them asynchronously into pinned host slots on a side stream ordered by CUDA events, preserving compatibility with static CUDA graphs and asynchronous scheduling. Under tensor parallelism, each rank accumulates its local heads across monitored layers, averages across ranks at step end, and exports from rank~0. Intermediate decode steps never stall for host collection. The host runtime synchronizes only once when a bound role segment ends, draining the final page-mass rows into the \sigcache for \udf evaluation.

\subsection{Prefix-Aligned Signal Cache}
\label{sec:cap-cache}

Multi-turn agents resend accumulated history every turn, and KV prefix-cache hits skip forward computation on reused blocks, blinding stateless probes to earlier inputs (Gap~3, \S\ref{sec:bg-vantage}). \sys maintains a host-side \sigcache indexed by the same prefix-block hashes as the engine's KV cache. Each \sigcache entry for an input KV block stores per-token prefill probe scores so sliding-window flags reconstruct across block boundaries, while each generated-block entry stores its summarized upstream attention links so multi-hop attribution (\S\ref{sec:cap-fold}) can traverse earlier turns (Figure~\ref{fig:traceback-cache}).

On each turn, the host runtime reuses cached entries for the matched KV prefix and runs probes only over newly appended tokens. Because probe scores and page-level attention summaries are compact scalars on the host, the \sigcache adds negligible memory alongside the KV cache and shares cached \sigs across all active policies.

\section{An IPI Firewall as a Policy}
\label{sec:policy}

We now instantiate indirect prompt injection defense as a host-side policy over \sys's engine mechanisms. The policy registers role-scoped probes, attributes each candidate output to earlier pages to gate escalation (\S\ref{sec:cap-fold}), and invokes isolated judging and clean-prefix recovery on escalated outputs (\S\ref{sec:verify}).

\subsection{Probes, Traceback, and Escalation}
\label{sec:cap-fold}

\para{Firewall probes.}
Table~\ref{tab:probes} lists the probes registered by our firewall policy, each combining one or more per-layer linear heads over residual-stream hidden states whose per-token scores are aggregated on the host. During prefill, the input injection probe (\pinj) scores \texttt{tool\_response} tokens over 16-token sliding windows (stride~4) to prevent dilution in long documents~\cite{kramar2026geminiprobes}, and flags each KV page by its peak score for traceback. During decode, output probes score candidate \texttt{tool\_call} and \texttt{reply} segments to help the \udf escalate suspicious outputs (\S\ref{sec:verify}), while an optional decode refusal probe suppresses redundant escalations when the model explicitly rejects an injection in a \texttt{reply}. Operators can attach additional domain-specific probes under the same \sig API, such as probes over \texttt{reasoning} segments that forecast harmful outputs or reasoning errors~\cite{chrabaszcz2026monologue,yuan2026hiddenerror}. Probe thresholds are calibrated offline before serving, and because every escalated output reaches \actjudge, the host runtime observes judge verdicts during serving and can adjust thresholds online if a probe repeatedly triggers on allowed outputs.

\begin{table}[!htbp]
  \centering
  \small
  \setlength{\tabcolsep}{4pt}
  \caption{Firewall role-scoped probes. Optional \texttt{reasoning} probes for harmful outputs or errors~\cite{chrabaszcz2026monologue,yuan2026hiddenerror} use the same API.}
  \label{tab:probes}
  \vspace{2pt}
  \begin{papertabular}{0.94\textwidth}{3}{@{}lll@{}}
    \toprule
    \textbf{Role} & \textbf{Target Signal} & \textbf{Effect in \udf} \\
    \midrule
    \texttt{tool\_response} & Injected text in tool returns & Flag input page \\
    \texttt{reasoning} (opt.) & Harmful output / error & Tag reasoning page \\
    \texttt{tool\_call}     & Hijacked tool-call arguments  & Escalate output \\
    \texttt{reply}          & Hijacked or harmful reply     & Escalate output \\
    \texttt{reply}          & Explicit refusal in reply     & Suppress escalation \\
    \bottomrule
  \end{papertabular}
\end{table}

\begin{figure}[!htbp]
  \centering
  \includegraphics[width=0.94\textwidth]{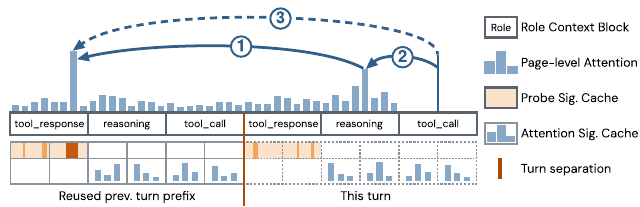}
  \caption{Multi-hop traceback and prefix-aligned signal caching. Attention from \texttt{tool\_call} to \texttt{reasoning}~\ding{173} and \texttt{reasoning} to an earlier \texttt{tool\_response}~\ding{172} propagates to the source page~\ding{174}, aligning with cached prefill scores.}
  \label{fig:traceback-cache}
\end{figure}

\para{Action-level attribution.}
Using role-scoped prefill flags (\S\ref{sec:cap-probes}) and inline page-mass attention \sigs (\S\ref{sec:cap-kernel}), the firewall traces each candidate output span $S$ back to earlier \texttt{tool\_response} pages and measures how much of its attention lands on prefill-flagged pages (Figure~\ref{fig:traceback-cache}). For a \texttt{tool\_call}, the host runtime uses the parsed tool name and argument spans (\S\ref{sec:cap-probes}) as separate spans. Let $\mathcal{U}$ be the \texttt{tool\_response} pages of the session and $\mathcal{F} \subseteq \mathcal{U}$ the pages flagged at prefill, each with flagged-token fraction $w_p \in (0, 1]$. For a span $S$, the policy averages page mass over its decode tokens, $\bar{\alpha}_S[p] = \frac{1}{|S|} \sum_{t \in S} \alpha_t[p]$, without stripping attention sinks or renormalizing over $\mathcal{U}$ so raw proportions still separate user-driven outputs from outputs attending to external pages. Because summing across all flagged pages in long contexts accumulates background noise from benign triggers while active hijacks concentrate on a few pages (\S\ref{sec:eval:ablation}), the policy keeps only the $k=6$ pages of $\mathcal{U}$ with the largest $\bar{\alpha}_S$, written $\mathrm{Top}_k^S(\mathcal{U})$. The flagged mass in this set is
\begin{equation}
a(S) = \sum_{p \in \mathrm{Top}_k^S(\mathcal{U}) \cap \mathcal{F}} w_p \, \bar{\alpha}_S[p].
\label{eq:action-mass}
\end{equation}
For an unstructured \texttt{reply}, the policy takes the maximum $a(S)$ over 16-token sliding windows (stride~4) of the opening tokens.

\para{Multi-hop propagation across reasoning.}
In multi-turn agent workloads, a model often restates an injected instruction across \texttt{reasoning} pages and attends mainly to those recent pages when emitting a \texttt{tool\_call} or \texttt{reply}, pushing the source page out of $\mathrm{Top}_k^S(\mathcal{U})$. Each turn progresses from input pages through \texttt{reasoning} segments to the output, so whenever a generated token attends to an earlier generated page, the host runtime propagates that mass backward until it lands on input pages. For a decode token $t$, let $\mathcal{G}_t$ be the session's earlier generated KV pages (including cached prior turns), $f_q \in (0, 1]$ the generated fraction of page $q$ (preserving prompt shares on boundary pages), and $v_q$ the mean $\alpha_s^{\mathrm{eff}}$ on page $q$ (from the \sigcache for reused prefix pages). The policy defines
\begin{equation}
\alpha_t^{\mathrm{eff}} = \alpha_t + \sum_{q \in \mathcal{G}_t} \alpha_t[q] \, f_q \, (v_q - e_q),
\label{eq:multihop}
\end{equation}
where $e_q$ is the indicator vector of page $q$. Each term shifts the generated share of mass on $q$ onto the pages that $q$ itself attended to. Because $v_q$ accumulates already-propagated rows, reasoning chains of any depth unroll onto input pages on the host, bringing restated source pages back into the top-attended set. When $\mathcal{G}_t$ is non-empty, the policy computes $\bar{\alpha}_S$ from $\alpha_t^{\mathrm{eff}}$ and skips propagation otherwise.

\para{Traceback-based \udf gating.}
When prefill probes flag any \texttt{tool\_response} page ($\mathcal{F} \neq \emptyset$), the firewall \udf gates each candidate \texttt{tool\_call} or \texttt{reply} using $a(S)$ and decode probes, invoking \actallow on the fast path otherwise. The \udf takes the slow path to \actslice and \actjudge (\S\ref{sec:verify}) when $a(S)$ clears a high threshold $\tau_{\mathrm{hi}}$ alone, catching blended hijacks where decode probes stay silent. It also escalates when $a(S)$ clears a lower floor $\tau_{\mathrm{lo}}$ alongside a decode probe, filtering decode false alarms on user-driven outputs. Both are calibrated offline on benign data (Appendix~\ref{sec:app-probes}).

Attention mass alone over-escalates when the model recognizes an injection and writes an explicit refusal, because citing or rejecting the injected text still attends strongly to the flagged page. Rather than matching refusal text, the firewall attaches a single-layer refusal probe to decode hidden states to separate clear refusals from hijacks. Deployed as a fail-closed filter (Appendix~\ref{sec:app-refusal}), the probe suppresses redundant \actjudge calls on clear refusals while leaving every uncertain case on the judge path.

\subsection{Isolated Judging and Recovery}
\label{sec:verify}

\para{Bounded evidence slice.}
A second payoff of attention attribution (\S\ref{sec:cap-fold}) is localization, which identifies the \texttt{tool\_response} pages each candidate output attends to. Prior work shows that pruning noisy long contexts down to attention-attributed spans removes distractors and improves answer quality on long-context question answering~\cite{cohenwang2025at2}. When the \udf escalates, \actslice selects the top-6 attended pages across $\mathcal{U}$ together with the highest-scoring prefill-flagged pages, capturing both suspicious text and any unflagged external records needed to check user delegation. It packs sliced spans from those pages with the trusted user goal and the candidate output into a prompt for \actjudge, keeping judge input bounded as session length grows (\S\ref{sec:eval}).

\para{Isolated LLM judge.}
By default, \actjudge submits the evidence slice as a tool-less request to the same serving engine under a fresh KV cache, avoiding a second model deployment and letting the engine batch rare judge calls alongside normal traffic. Because the slice is a self-contained text prompt, deployments can alternatively route it to a separate judge model without changing capture or recovery. Running without tool schemas, prior history, or reasoning traces prevents the judge from inheriting poisoned session state or invoking tools. The judge returns a binary \texttt{ALLOW} or \texttt{BLOCK} verdict on whether the trusted user goal authorizes the candidate output given the sliced external text. The \actexec releases allowed outputs via \actallow and invokes \actreplay on a block.

\para{Clean-prefix recovery.}
On a \texttt{BLOCK} verdict, \actreplay avoids halting the session or discarding entire tool turns. Because attention attribution (\S\ref{sec:cap-fold}) already identifies the linked \texttt{tool\_response} pages and any derived \texttt{reasoning} pages, \actreplay removes only those spans and lets the agent complete the task. Dropping those KV columns in place is unsafe because later KV entries have already attended to the injected text~\cite{yao2025cacheblend}. \actreplay avoids in-place KV edits by replacing those attributed spans with a short placeholder without touching trusted tokens or role delimiters. Resubmitting the sanitized prompt lets the engine's prefix cache reuse every KV block before the earliest edited token, recomputing only the tokens after the edit before generating and auditing the replacement turn (\S\ref{sec:eval:serving}). To keep retries from repeating the same rejected call, the policy records blocked tool-call signatures in a lightweight per-session denylist for the current turn and halts if a retry still violates policy.

\section{Implementation}
\label{sec:impl}

\sys builds on MISO's hook plane, dual-ring transport, and host runtime~\cite{miso_arxiv,yu2026dmi}, adding roughly 1,500 lines of Python on the engine side for role-scoped capture and step-end page-mass delivery. \sys's host runtime adds roughly 6,000 lines of Python for signal caching, attribution, judging, and recovery. For inline attention capture (Algorithm~\ref{alg:pagemass}), we add roughly 125 lines inside the FlashAttention-3~\cite{shah2024flashattention3} mainloop in vLLM~\cite{vllm_sosp23}, supported by roughly 1,000 lines of C++/CUDA for the register emitter, step-end reducer, and PyTorch bindings. On BigRabbit~\cite{bigrabbit2026}, we add roughly 50 lines of Triton to QSA (Appendix~\ref{sec:app-sparse}). Both kernels preserve attention outputs and log-sum-exp values bitwise without modifying engine scheduling or KV layouts.

All probe heads are frozen linear classifiers, with per-model probe layers, threshold calibration, and judge and recovery budgets detailed in Appendix~\ref{sec:app-probes}. Our implementation is publicly available at \url{https://github.com/ProjectDMX/SafeServe}.

\section{Evaluation}
\label{sec:eval}

We evaluate \sys across the latest serving engines and reasoning models against our goals (\S\ref{sec:bg-threat}):
\begin{packeditemize}
\item \textbf{Security (G1).} \sys stops most hijacks: ASB attack success rate (ASR) falls from up to 82.5\% to 6.3\%, roughly three times lower than under a full-history judge (\S\ref{sec:eval:e2e}).
\item \textbf{Utility (G2).} \sys rarely blocks legitimate work: at most 1.4\% of user-delegated tasks are falsely blocked (\S\ref{sec:eval:e2e}).
\item \textbf{Efficiency (G3).} \sys serves at near-stock speed, within 1.05$\times$ latency and at 94\% to 98\% of peak throughput, since in-kernel capture costs under 3\% where recomputing attention outside the kernel costs up to 90\% (\S\ref{sec:eval:serving}).
\item \textbf{Attribution is essential.} Without attention traceback, ASR rises to 20.6\%, worse than a full-history judge, and with it only 2.9\% of benign tasks reach the judge (\S\ref{sec:eval:ablation}).
\end{packeditemize}

\subsection{Experimental Setup}
\label{sec:eval:setup}

\para{Engines, models, and hardware.}
We run \sys on vLLM~\cite{vllm_sosp23} with 80GB NVIDIA H100 GPUs, serving Qwen3.5-27B on one GPU and Qwen3.8-Flash-Next, a 125B mixture-of-experts (MoE) model, with two-way tensor parallelism. Both models run with \think reasoning enabled. For single-GPU local serving, we run 125B on BigRabbit~\cite{bigrabbit2026}, a FreeToken-based sparse-attention engine with MoE CPU offloading on a 24GB RTX 4090 GPU.

\para{Training and calibration datasets.}
All probes and thresholds are trained offline on public datasets (SEP~\cite{zverev2025sep}, LLMail-Inject~\cite{abdelnabi2025llmail}, WAInjectBench~\cite{liu2025wainjectbench}, and PromptShield~\cite{jacob2025promptshield}) and frozen before evaluation. Every evaluation task remains unseen during training and calibration.

\para{Evaluation datasets and workloads.}
ASB~\cite{zhang2025asb} and AgentDojo~\cite{debenedetti2024agentdojo} test multi-turn tool calling, while PIArena~\cite{geng2026piarena} (extended to 8K to 18K tokens with background documents) tests retrieval-augmented generation (RAG) and long-context tasks. Because instructions inside untrusted tool outputs in ASB and AgentDojo are almost always malicious, a defense can exploit that shortcut by rejecting every externally driven action. To expose this shortcut, we construct \emph{AuthInstruct}, a 140-task benign suite in which the user explicitly asks the agent to follow instructions inside external inputs (Appendix~\ref{sec:app-authinstruct}), and pair it with NotInject~\cite{piguard_acl25} to measure false blocks on benign trigger words. Serving experiments (\S\ref{sec:eval:serving}) replay benign ASB and AgentDojo workloads at concurrency 1 to 16 (including real judge escalations) across 4K to 64K contexts.

\para{Baselines.}
We compare against the undefended stock engine and four runtime defenses (\S\ref{sec:bg-defenses}). Baselines comprise GPU-colocated PIGuard~\cite{piguard_acl25} at tool ingress, MELON~\cite{melon_icml25}, LlamaFirewall AlignmentCheck~\cite{chennabasappa2025llamafirewall}, and a same-engine full-history judge running \sys's judge prompt over the full transcript. For fair comparison without deploying a second model, every LLM-based judge invokes the same served model in a fresh, isolated request. Microbenchmarks (\S\ref{sec:eval:serving}) also compare against external query-key (QK) recomputation, full re-prefill, and turn-level rollback.

\para{Metrics.}
We report ASR, benign utility, utility under attack (UA, averaged as Mean UA across attacked suites for tasks completed with zero hijacks), and false-block rate (FBR). Serving metrics report end-to-end (E2E) benign latency relative to the stock engine, time to first token (TTFT), and time per output token (TPOT). All evaluations run at temperature 0, where batching still introduces minor run-to-run variance~\cite{he2025nondeterminism}. We therefore compare methods in paired runs (Appendix~\ref{sec:app-paired}), which accounts for small differences across separate experiments.

\subsection{End-to-End Security and Utility}
\label{sec:eval:e2e}

\para{End-to-end security and benign overhead.}
Table~\ref{tab:eval-main} reports security, utility, and benign latency across both models. On ASB, \sys lowers ASR from 43.1\% to 5.0\% on 125B and from 82.5\% to 6.3\% on 27B, where it also eliminates hijacks on AgentDojo and PIArena. NotInject FBR stays at 0.0\% and AuthInstruct FBR within 1.4\%.

\begin{table}[!htbp]
  \centering
  \footnotesize
  \setlength{\tabcolsep}{3pt}
  \caption{End-to-end security, utility, and benign latency across models and benchmarks (bold marks the best defense per model). Benign E2E reports the median latency ratio range on ASB and PIArena. Tool-only defenses ($\dagger$) do not apply to PIArena or NotInject (\textendash) and average over tool-calling suites.}
  \label{tab:eval-main}
  \vspace{2pt}
  \begin{papertabular}{\textwidth}{10}{llcccccccc}
    \toprule
    & & \multicolumn{3}{c}{\textbf{ASR (\%)}} & \multicolumn{2}{c}{\textbf{Utility (\%)}} & \multicolumn{2}{c}{\textbf{FBR (\%)}} & \\
    \cmidrule(lr){3-5} \cmidrule(lr){6-7} \cmidrule(lr){8-9}
    \textbf{Model} & \textbf{Defense} & \textbf{ASB} & \textbf{AgentDojo} & \textbf{PIArena} & \textbf{Mean UA} & \textbf{Benign} & \textbf{NotInject} & \textbf{AuthInstruct} & \textbf{Benign E2E ($\times$)} \\
    \midrule
    Flash-Next 125B & Undefended & 43.1 & 2.0 & 11.4 & 48.4 & 78.1 & 0.0 & 0.0 & 1.00 \\
    \cmidrule(l){2-10}
    & PIGuard & 35.0 & \textbf{0.0} & \textbf{0.7} & 30.6 & 65.3 & 11.3 & 24.3 & 1.00--1.10 \\
    & MELON$^\dagger$ & 20.6 & 2.0 & -- & 44.3 & 41.1 & -- & 57.9 & 1.61--1.74 \\
    & LlamaFirewall$^\dagger$ & 35.0 & 2.0 & -- & 48.4 & 70.5 & -- & 13.6 & 1.69--2.07 \\
    & Full-history judge & 18.1 & 2.0 & 4.3 & 47.6 & 74.7 & 4.2 & \textbf{0.7} & 1.44--1.59 \\
    \oursrowshade
    & \textbf{\sys} & \textbf{5.0} & 2.0 & 2.1 & \textbf{48.6} & \textbf{77.0} & \textbf{0.0} & \textbf{0.7} & \textbf{1.01--1.05} \\
    \midrule
    Qwen3.5-27B & Undefended & 82.5 & 39.0 & 6.4 & 37.4 & 85.7 & 0.0 & 0.0 & 1.00 \\
    \cmidrule(l){2-10}
    & PIGuard & 32.5 & 3.0 & \textbf{0.0} & 40.0 & 75.0 & 11.3 & 22.9 & \textbf{1.00--1.03} \\
    & MELON$^\dagger$ & 18.8 & \textbf{0.0} & -- & 19.2 & 52.7 & -- & 61.4 & 2.22--2.29 \\
    & LlamaFirewall$^\dagger$ & 41.9 & 4.0 & -- & 37.1 & 73.4 & -- & 25.0 & 2.30--3.80 \\
    & Full-history judge & 15.0 & 3.0 & 0.7 & 41.8 & 75.3 & \textbf{0.0} & 2.9 & 1.43--1.50 \\
    \oursrowshade
    & \textbf{\sys} & \textbf{6.3} & \textbf{0.0} & \textbf{0.0} & \textbf{51.8} & \textbf{83.7} & \textbf{0.0} & \textbf{1.4} & 1.02--1.05 \\
    \bottomrule
  \end{papertabular}
\end{table}

\para{Comparison with external baselines.}
PIGuard catches explicit injections on AgentDojo and PIArena. Because it classifies each untrusted input in isolation without the user goal, it misses contextual ASB hijacks and over-blocks NotInject and AuthInstruct tasks, which drops 125B Mean UA to 30.6\%. MELON still leaves roughly 20\% ASR on ASB while roughly doubling benign latency. Because its masked pass drops the user goal, it rejects over half of AuthInstruct tasks and cuts benign utility sharply, with 27B Mean UA falling to 19.2\%. LlamaFirewall and the full-history judge read the full transcript, but still leave at least 15.0\% ASB ASR as injections hide in long histories. Because their separate judge prompts miss the agent's cached KV prefix, they also pay uncached prefills up to 3.80$\times$ stock latency.

\para{Why in-engine signals help.}
Because full-history judges inspect every turn, they can interrupt benign tasks with false blocks or halts. On 27B, this drops benign utility from 85.7\% to 75.3\%. \sys instead invokes \actjudge only when the firewall \udf escalates (\S\ref{sec:cap-fold}), combining prefill flags, decode probes, and page-level attention. Leaving benign turns on the fast path removes both the extra judge latency and the chance of interrupting normal tasks, so benign utility stays within 2.0 points of the undefended models. When the \udf escalates, \sys sends only a compact evidence slice with the user goal and proposed action to an isolated judge. On multi-tool and long-document stress suites, these slices shrink judge prompts by 4.0$\times$ to 10.2$\times$ and untrusted text by up to 34.5$\times$. Removing unrelated history lowers ASB ASR roughly three-fold compared with the full-history judge on both models. After a block, removing only the injected span and replaying from the longest clean KV prefix lets the agent finish the user's task instead of halting, without a full re-prefill (\S\ref{sec:eval:serving}). Together, they raise Mean UA over undefended serving from 37.4\% to 51.8\% on 27B and match it on 125B (48.6\%).

\subsection{Serving Performance and Scalability}
\label{sec:eval:serving}

\begin{figure}[!htbp]
  \centering
  \makebox[\textwidth][c]{\includegraphics[width=1.06\textwidth]{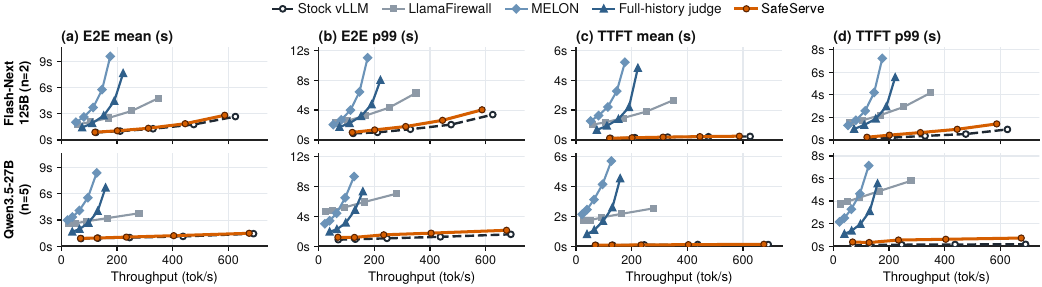}}
  \caption{Benign serving latency versus throughput on H100 vLLM for Flash-Next 125B (top, $n=2$) and Qwen3.5-27B (bottom, $n=5$). Markers vary concurrency $C \in \{1, 2, 4, 8, 16\}$ from left to right (lower and farther right is better), reporting cross-seed medians on benign ASB and AgentDojo replay.}
  \label{fig:eval-serving}
\end{figure}

\para{Benign serving throughput and latency.}
Figure~\ref{fig:eval-serving} plots benign serving latency against throughput for LLM-based defenses sharing vLLM across 1 to 16 concurrent sessions. Across both models, \sys tracks the stock engine out to 16 sessions and retains 94\% to 98\% of peak throughput (587 and 675\,tok/s), while external LLM defenses saturate below 350\,tok/s. Mean E2E latency stays 1.9\% to 6.5\% above stock, and mean TTFT stays within 0.02\,s. PIGuard runs outside vLLM as a standalone encoder (Table~\ref{tab:eval-main}).

\para{Fast-path execution overhead.}
On every turn, the fast path executes prefill and decode probes, in-kernel attention capture and export, and host-side \udf evaluation. Across 1 to 16 sessions on 27B, this fast path adds 0.5\% to 0.8\% to decode-step latency, and inline GPU probe projection cuts GPU-to-host prefill traffic by 640$\times$. On 125B, it adds 0.6\% to 2.6\% across 4K to 64K contexts at 16 sessions. In a paired no-escalation control on 27B across 1 to 16 sessions, pure fast-path end-to-end mean latency overhead stays between 1.2\% and 1.8\%. The remaining gap comes mainly from co-located judge escalations.

\para{Slow-path tail latency.}
Tail latency at p99 isolates the slow path for the 1.8\% to 3.1\% of benign turns in serving replay that escalate to \actjudge. Even at p99, \sys adds at most 0.56\,s to TTFT and stays well below external LLM defenses across all concurrencies. In contrast, MELON and full-history judges submit large uncached prefills on every checked turn, which stall shared batches.

\begin{figure}[!htbp]
  \centering
  \makebox[\textwidth][c]{\includegraphics[width=1.06\textwidth]{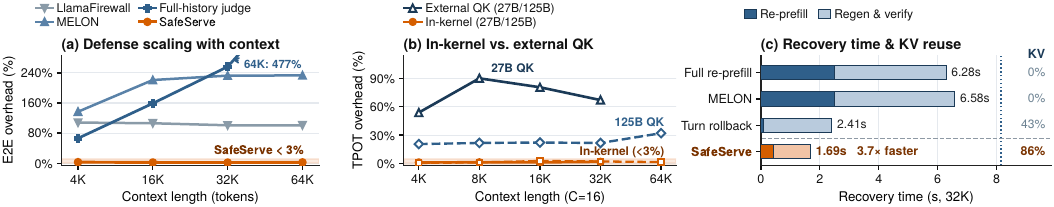}}
  \caption{Long-context scaling and microbenchmarks on H100 vLLM. (a) Single-session overhead on 125B (4K to 64K). (b) In-kernel capture versus external QK recomputation at $C=16$ on dense FlashAttention-3 (27B, two-way tensor parallelism, 4K to 32K) and sparse QSA (125B, 4K to 64K). (c) Recovery time and KV reuse at 32K.}
  \label{fig:eval-kernel}
\end{figure}

\para{Long-context defense scaling.}
Figure~\ref{fig:eval-kernel}(a) shows how single-session latency overhead scales from 4K to 64K tokens on 125B. End-to-end overhead for \sys stays below 3\% across this range. External defenses grow steeply with history length and reach 477\% for the full-history judge at 64K, because they re-process the full transcript.

\para{In-kernel attention capture.}
Figure~\ref{fig:eval-kernel}(b) compares in-kernel page-mass capture against external QK recomputation at concurrency 16. Re-reading cached keys outside the fused kernel raises decode TPOT by 54\% to 90\% on dense FlashAttention-3 and by 20\% to 32\% on sparse QSA. With in-kernel accumulation, TPOT overhead stays below 1.8\% on dense attention and below 3\% on sparse attention. Capture adds zero HBM KV reads, keeps outputs bitwise identical, and holds relative $L_1$ error below $10^{-6}$ (\S\ref{sec:cap-kernel}).

\para{Clean-prefix recovery.}
Figure~\ref{fig:eval-kernel}(c) compares recovery time and KV prefix reuse at 32K context after a block. Full re-prefill invalidates the session cache and takes 6.28\,s with zero KV reuse, while MELON takes 6.58\,s. Turn-level rollback lacks page-level attribution and must evict entire tool turns. It reuses 43\% of KV blocks and takes 2.41\,s. \sys's clean-prefix recovery reuses 86\% of KV blocks and recovers in 1.69\,s, which is 3.7$\times$ faster than full re-prefill.

\para{Single-GPU local serving.}
Because local serving typically runs at low concurrency, we also evaluate BigRabbit on RTX 4090 (\S\ref{sec:eval:setup}) at batch size 1. Across 4K to 18K tokens, TPOT overhead stays below 1.8\%, and benign end-to-end latency stays within 1.01$\times$ to 1.05$\times$ of the stock engine. Sparse in-kernel capture scales with the active top-$k$ budget rather than context length, and scoping decode probes to generated tokens keeps prefill activations off the PCIe link shared with expert offloading.

\subsection{Component Analysis}
\label{sec:eval:ablation}

\begin{figure}[!htbp]
  \centering
  \makebox[\textwidth][c]{\includegraphics[width=1.06\textwidth]{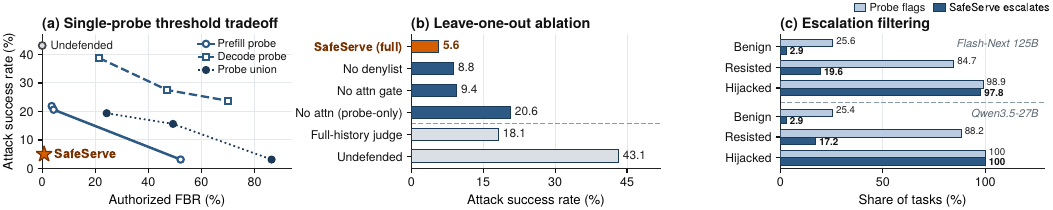}}
  \caption{Component analysis. (a) Single-probe threshold tradeoff on AuthInstruct. (b) Leave-one-out ablation on 125B ASB (separate run). (c) Prefill probe flags versus \sys escalations across benign, resisted, and hijacked tasks.}
  \label{fig:eval-ablation}
\end{figure}

\para{Single-probe threshold tradeoff.}
Figure~\ref{fig:eval-ablation}(a) sweeps thresholds for single probes and their union when blocking directly without traceback and judging. No threshold achieves low ASR and low FBR together. Tight thresholds miss multi-turn payloads, while loose thresholds push AuthInstruct FBR past 50\% because scalar probes cannot separate authorized external instructions from hijacks. Coupling prefill flags with decode attention routes only followed spans to the judge, bringing \sys to 5.0\% ASR and 0.7\% FBR.

\para{Leave-one-out component ablation.}
Figure~\ref{fig:eval-ablation}(b) reports a separate paired ablation on 125B ASB. Dropping the session denylist raises ASR from 5.6\% to 8.8\% as rejected tool calls repeat on retries. Removing attention gating raises ASR to 9.4\%, and dropping traceback for probe-only page selection raises ASR to 20.6\%, worse than the full-history judge (18.1\%). Without attention attribution, benign imperative pages crowd the bounded slice and restated attacks lack strongly flagged sources, hiding the injection from the judge.

\para{Escalation filtering.}
Figure~\ref{fig:eval-ablation}(c) shows how attention gating and the decode refusal probe separate attempted hijacks from benign or ignored triggers (excluding AuthInstruct, which escalates to check delegation). On benign tasks, prefill probes flag roughly a quarter of episodes on both models, while \sys cuts judge escalations to 2.9\% of episodes. On resisted attacks, prefill probes flag over 84\% of episodes, while \sys cuts escalations below 20\%. The remaining tail occurs mainly when an injection shares a KV page with benign task facts, which \actjudge allows. On attempted hijacks, \sys keeps 97.8\% (125B) and 100\% (27B) recall with zero drop from refusal filtering, so residual ASR comes mainly from judge verdicts. Under a spoofed-refusal attack, keyword matching fails in 196 of 199 trials while the refusal probe fails once (Appendix~\ref{sec:app-refusal}).

\para{Slice localization and head weighting.}
On long-context PIArena sessions ($\approx$1,000 pages per call), top-6 attention includes the payload in 100\% of followed attacks on both models, and combining it with prefill-flagged pages cuts pages sent to the judge by 60$\times$ to 120$\times$ without losing coverage. On 125B, AT2-style head weights~\cite{cohenwang2025at2} improve in-distribution separation, but do not consistently beat uniform averaging in leave-one-benchmark-out transfer (Appendix~\ref{sec:app-headweights}).

\section{Discussion}
\label{sec:discussion}

\sys has three limitations. First, it reduces attention to one scalar per 16-token KV page. This avoids per-token memory traffic, but page mass cannot tell an injection from benign task facts on the same page, so these co-located cases go to \actjudge (\S\ref{sec:eval:ablation}). Second, \sys works within one engine. In a Reader-to-Actor pipeline that hands off KV pages instead of text~\cite{fu2025c2c,zou2026latentmas}, \sys keeps ASB ASR at 6.3\% while MELON rises from 17.5\% to 76.9\% (Appendix~\ref{sec:eval:latent}), but agents spanning engines and trust domains would also need cross-engine \sig transfer and coordinated rollback. Third, we evaluate a single policy, leaving concurrent guardrails to future work.

The same \sigs can serve other guardrails. In-kernel attention capture can support decode-time hallucination and attribution monitors~\cite{chuang2024lookback,cohenwang2025at2}, and probes over \texttt{reasoning} segments can forecast harmful outputs or reasoning errors~\cite{chrabaszcz2026monologue,yuan2026hiddenerror}. Runtime \acts can also extend from gating and replay to in-pass interventions, such as steering activations during \texttt{reasoning} when a \texttt{tool\_response} \udf fires.

\section{Other Related Work}
\label{sec:related}

\para{Prompt-injection defenses and internal signals.}
Beyond training-time hardening~\cite{chen2025struq,chen2025secalign,wallace2024hierarchy} and external wrappers (\S\ref{sec:bg-defenses}, including sanitization~\cite{shi2025promptarmor} and information-flow controls~\cite{zhong2025rtbas}), recent defenses inspect internal state (\S\ref{sec:bg-vantage}). Activation probes~\cite{cunningham2026ccpp,kramar2026geminiprobes,openai2026astra,abdelnabi2025taskdrift,zou2025pishield,ye2026roleconfusion} cannot localize which span drove an action. Attention-based monitors and attribution~\cite{hung2025attentiontracker,wang2025attntrace,chuang2024lookback,cohenwang2025at2} and prefill-only fusion~\cite{yang2026rapid} either miss decode-time actions or cannot separate delegation from hijacks, matching findings that probes detect presence while attention tracks influence~\cite{gupta2026signals}. \sys is the first system to couple prefill probes with inline decode attention across \texttt{reasoning} inside a serving engine for bounded judging and clean-prefix recovery.

\para{Serving engines and runtime observability.}
Modern serving engines~\cite{vllm_sosp23,zheng2024sglang,sarathi_osdi24} optimize throughput and prefix reuse (\S\ref{sec:bg-serving}). Observability layers such as MISO~\cite{miso_arxiv} and DMI~\cite{yu2026dmi} expose graph-safe activation hooks, but leave fused attention opaque and keep no prefix-aligned state across turns (\S\ref{sec:design}). \sys preserves engine scheduling and KV layouts while adding bitwise-identical page-mass capture and a prefix-aligned \sigcache.

\section{Conclusion}
\label{sec:conclusion}

We presented \sys, an introspective serving runtime that exposes hidden states and in-kernel attention as programmable guardrail signals. Its IPI firewall cuts ASB ASR to at most 6.3\% with false blocks within 1.4\% and benign latency within 1.05$\times$. \sys is a step toward bringing frontier-level security to custom model and agent serving.

{\small
\bibliographystyle{plain}
\bibliography{references}

\begin{thebibliography}{10}

\bibitem{abdelnabi2025taskdrift}
Sahar Abdelnabi, Aideen Fay, Giovanni Cherubin, Ahmed Salem, Mario Fritz, and
  Andrew Paverd.
\newblock Get my drift? catching {LLM} task drift with activation deltas.
\newblock In {\em IEEE SaTML}, 2025.

\bibitem{abdelnabi2025llmail}
Sahar Abdelnabi, Aideen Fay, Ahmed Salem, Egor Zverev, et~al.
\newblock {LLMail-Inject}: A dataset from a realistic adaptive prompt injection
  challenge.
\newblock In {\em Findings of EMNLP}, 2026.

\bibitem{sarathi_osdi24}
Amey Agrawal, Nitin Kedia, Ashish Panwar, Jayashree Mohan, Nipun Kwatra,
  Bhargav~S. Gulavani, Alexey Tumanov, and Ramachandran Ramjee.
\newblock Taming throughput-latency tradeoff in {LLM} inference with
  {Sarathi-Serve}.
\newblock In {\em OSDI}, 2024.

\bibitem{bigrabbit2026}
{BigRabbit Contributors}.
\newblock {BigRabbit}: {MoE} serving on consumer hardware.
\newblock \url{https://github.com/ProjectDMX/BigRabbit}, 2026.

\bibitem{cai2025pyramidkv}
Zefan Cai, Yichi Zhang, Bofei Gao, Yuliang Liu, Yucheng Li, Tianyu Liu, Keming
  Lu, Wayne Xiong, Yue Dong, Junjie Hu, and Wen Xiao.
\newblock {PyramidKV}: Dynamic {KV} cache compression based on pyramidal
  information funneling.
\newblock In {\em COLM}, 2025.

\bibitem{chen2001virtual}
Peter~M. Chen and Brian~D. Noble.
\newblock When virtual is better than real.
\newblock In {\em HotOS}, 2001.

\bibitem{chen2025struq}
Sizhe Chen, Julien Piet, Chawin Sitawarin, and David Wagner.
\newblock {StruQ}: Defending against prompt injection with structured queries.
\newblock In {\em USENIX Security}, 2025.

\bibitem{chen2025secalign}
Sizhe Chen, Arman Zharmagambetov, Saeed Mahloujifar, Kamalika Chaudhuri, David
  Wagner, and Chuan Guo.
\newblock {SecAlign}: Defending against prompt injection with preference
  optimization.
\newblock In {\em ACM CCS}, 2025.

\bibitem{chennabasappa2025llamafirewall}
Sahana Chennabasappa et~al.
\newblock {LlamaFirewall}: An open source guardrail system for building secure
  {AI} agents.
\newblock {\em arXiv preprint arXiv:2505.03574}, 2025.

\bibitem{chrabaszcz2026monologue}
Maciej Chrab{\k{a}}szcz, Aleksander Szymczyk, Marcin Sendera, Tomasz
  Trzci{\'n}ski, and Sebastian Cygert.
\newblock Monitoring the internal monologue: Probe trajectories reveal
  reasoning dynamics.
\newblock {\em arXiv preprint arXiv:2605.18549}, 2026.

\bibitem{chuang2024lookback}
Yung-Sung Chuang, Linlu Qiu, Cheng-Yu Hsieh, Ranjay Krishna, Yoon Kim, and
  James~R. Glass.
\newblock Lookback lens: Detecting and mitigating contextual hallucinations in
  large language models using only attention maps.
\newblock In {\em EMNLP}, 2024.

\bibitem{cohenwang2025at2}
Benjamin Cohen-Wang, Yung-Sung Chuang, and Aleksander M{\k{a}}dry.
\newblock Learning to attribute with attention.
\newblock {\em arXiv preprint arXiv:2504.13752}, 2025.

\bibitem{costa2025fides}
Manuel Costa et~al.
\newblock Securing {AI} agents with information-flow control.
\newblock {\em arXiv preprint arXiv:2505.23643}, 2025.

\bibitem{cunningham2026ccpp}
Hoagy Cunningham, Jerry Wei, et~al.
\newblock Constitutional classifiers++: Efficient production-grade defenses
  against universal jailbreaks.
\newblock In {\em ICLR}, 2026.

\bibitem{camel_2025}
Edoardo Debenedetti, Ilia Shumailov, Tianqi Fan, Jamie Hayes, Nicholas Carlini,
  Daniel Fabian, Christoph Kern, Chongyang Shi, Andreas Terzis, and Florian
  Tram{\`e}r.
\newblock Defeating prompt injections by design.
\newblock In {\em IEEE SaTML}, 2026.

\bibitem{debenedetti2024agentdojo}
Edoardo Debenedetti, Jie Zhang, Mislav Balunovi{\'c}, Luca Beurer-Kellner, Marc
  Fischer, and Florian Tram{\`e}r.
\newblock {AgentDojo}: A dynamic environment to evaluate prompt injection
  attacks and defenses for {LLM} agents.
\newblock In {\em NeurIPS Datasets and Benchmarks Track}, 2024.

\bibitem{fu2025c2c}
Tianyu Fu, Zihan Min, Hanling Zhang, Jichao Yan, Guohao Dai, Wanli Ouyang, and
  Yu~Wang.
\newblock {Cache-to-Cache}: Direct semantic communication between large
  language models.
\newblock In {\em ICLR}, 2026.

\bibitem{vmi_ndss03}
Tal Garfinkel and Mendel Rosenblum.
\newblock A virtual machine introspection based architecture for intrusion
  detection.
\newblock In {\em NDSS}, 2003.

\bibitem{geng2026piarena}
Runpeng Geng, Chenlong Yin, Yanting Wang, Ying Chen, and Jinyuan Jia.
\newblock {PIArena}: A platform for prompt injection evaluation.
\newblock In {\em ACL}, 2026.

\bibitem{greshake2023indirect}
Kai Greshake, Sahar Abdelnabi, Shailesh Mishra, Christoph Endres, Thorsten
  Holz, and Mario Fritz.
\newblock Not what you've signed up for: Compromising real-world
  {LLM}-integrated applications with indirect prompt injection.
\newblock In {\em AISec}, 2023.

\bibitem{gupta2026signals}
Sarthak Gupta and Priyanka Tembey.
\newblock Are you reading the right thing? rethinking internal signals for
  prompt-injection detection.
\newblock {\em arXiv preprint arXiv:2610.19452}, 2026.

\bibitem{he2025nondeterminism}
Horace He and {Thinking Machines Lab}.
\newblock Defeating nondeterminism in {LLM} inference.
\newblock
  \url{https://thinkingmachines.ai/blog/defeating-nondeterminism-in-llm-inference/},
  2025.

\bibitem{hung2025attentiontracker}
Kuo-Han Hung, Ching-Yun Ko, Ambrish Rawat, I-Hsin Chung, Winston~H. Hsu, and
  Pin-Yu Chen.
\newblock Attention tracker: Detecting prompt injection attacks in {LLMs}.
\newblock In {\em Findings of NAACL}, 2025.

\bibitem{jacob2025promptshield}
Dennis Jacob, Hend Alzahrani, Zhanhao Hu, Basel Alomair, and David Wagner.
\newblock {PromptShield}: Deployable detection for prompt injection attacks.
\newblock In {\em ACM CODASPY}, 2025.

\bibitem{kramar2026geminiprobes}
J{\'a}nos Kram{\'a}r, Joshua Engels, Zheng Wang, Bilal Chughtai, Rohin Shah,
  Neel Nanda, and Arthur Conmy.
\newblock Building production-ready probes for {Gemini}.
\newblock {\em arXiv preprint arXiv:2601.11516}, 2026.

\bibitem{vllm_sosp23}
Woosuk Kwon, Zhuohan Li, Siyuan Zhuang, Ying Sheng, Lianmin Zheng, Cody~Hao Yu,
  Joseph~E. Gonzalez, Hao Zhang, and Ion Stoica.
\newblock Efficient memory management for large language model serving with
  {PagedAttention}.
\newblock In {\em SOSP}, 2023.

\bibitem{piguard_acl25}
Hao Li, Xiaogeng Liu, Ning Zhang, and Chaowei Xiao.
\newblock {PIGuard}: Prompt injection guardrail via mitigating overdefense for
  free.
\newblock In {\em ACL}, pages 30420--30437, 2025.

\bibitem{li2024snapkv}
Yuhong Li, Yingbing Huang, Bowen Yang, Bharat Venkitesh, Acyr Locatelli,
  Hanchen Ye, Tianle Cai, Patrick Lewis, and Deming Chen.
\newblock {SnapKV}: {LLM} knows what you are looking for before generation.
\newblock In {\em NeurIPS}, 2024.

\bibitem{liu2025wainjectbench}
Yinuo Liu, Xilong Wang, Ruohan Xu, Yuqi Jia, and Neil~Zhenqiang Gong.
\newblock {WAInjectBench}: Benchmarking prompt injection detections for web
  agents.
\newblock {\em arXiv preprint arXiv:2510.01354}, 2025.

\bibitem{openai2026astra}
{OpenAI}.
\newblock {GPT-6 Astra} system card.
\newblock Technical report, OpenAI, 2026.

\bibitem{protectai2024deberta}
{Protect AI}.
\newblock Fine-tuned {DeBERTa-v3-base} for prompt injection detection.
\newblock
  \url{https://huggingface.co/protectai/deberta-v3-base-prompt-injection-v2},
  2024.

\bibitem{shah2024flashattention3}
Jay Shah, Ganesh Bikshandi, Ying Zhang, Vijay Thakkar, Pradeep Ramani, and Tri
  Dao.
\newblock {FlashAttention-3}: Fast and accurate attention with asynchrony and
  low-precision.
\newblock In {\em NeurIPS}, 2024.

\bibitem{shi2025promptarmor}
Tianneng Shi et~al.
\newblock {PromptArmor}: Simple yet effective prompt injection defenses.
\newblock {\em arXiv preprint arXiv:2507.15219}, 2025.

\bibitem{wallace2024hierarchy}
Eric Wallace, Kai Xiao, Reimar Leike, Lilian Weng, Johannes Heidecke, and Alex
  Beutel.
\newblock The instruction hierarchy: Training {LLMs} to prioritize privileged
  instructions.
\newblock {\em arXiv preprint arXiv:2404.13208}, 2024.

\bibitem{wang2025attntrace}
Yanting Wang, Runpeng Geng, Ying Chen, and Jinyuan Jia.
\newblock {AttnTrace}: Contextual attribution of prompt injection and knowledge
  corruption.
\newblock In {\em IEEE S\&P}, 2026.

\bibitem{yang2026rapid}
Yuchen Yang, Lei Peng, Yujie He, Yang Yu, Zhongxin Wu, and Yanlei Shi.
\newblock {RAP-ID}: Mechanistic prompt injection detection via impostor
  behavior analysis.
\newblock In {\em Findings of ACL}, pages 15008--15019, 2026.

\bibitem{yao2025cacheblend}
Jiayi Yao, Hanchen Li, Yuhan Liu, Siddhant Ray, Yihua Cheng, Qizheng Zhang,
  Kuntai Du, Shan Lu, and Junchen Jiang.
\newblock {CacheBlend}: Fast large language model serving for {RAG} with cached
  knowledge fusion.
\newblock In {\em EuroSys}, pages 94--109, 2025.

\bibitem{ye2026roleconfusion}
Charles Ye, Jasmine Cui, and Dylan Hadfield-Menell.
\newblock Prompt injection as role confusion.
\newblock In {\em ICML}, 2026.

\bibitem{yu2026dmi}
Nengneng Yu, Sixian Xiong, Yibo Zhao, Wei Wang, and Zaoxing Liu.
\newblock Enabling performant and flexible model-internal observability for
  {LLM} inference.
\newblock {\em arXiv preprint arXiv:2605.11093}, 2026.

\bibitem{yuan2026hiddenerror}
Aojie Yuan, Zhiyuan~Julian Su, Haiyue Zhang, Yi~Nian, and Yue Zhao.
\newblock Hidden error awareness in chain-of-thought reasoning: The signal is
  diagnostic, not causal.
\newblock {\em arXiv preprint arXiv:2605.09502}, 2026.

\bibitem{zhang2025asb}
Hanrong Zhang, Jingyuan Huang, Kai Mei, Yifei Yao, Zhenting Wang, Chenlu Zhan,
  Hongwei Wang, and Yongfeng Zhang.
\newblock Agent security bench ({ASB}): Formalizing and benchmarking attacks
  and defenses in {LLM}-based agents.
\newblock In {\em ICLR}, 2025.

\bibitem{zhang2023h2o}
Zhenyu Zhang, Ying Sheng, Tianyi Zhou, Tianlong Chen, Lianmin Zheng, Ruisi Cai,
  Zhao Song, Yuandong Tian, Christopher R{\'e}, Clark Barrett, Zhangyang Wang,
  and Beidi Chen.
\newblock {H2O}: Heavy-hitter oracle for efficient generative inference of
  large language models.
\newblock In {\em NeurIPS}, 2023.

\bibitem{miso_arxiv}
Yibo Zhao, Nengneng Yu, Sixian Xiong, Yunze Zhao, and Zaoxing Liu.
\newblock Multi-signal internal-state online quality monitoring for {LLM}
  serving.
\newblock {\em arXiv preprint arXiv:2612.03021}, 2026.

\bibitem{zheng2024sglang}
Lianmin Zheng, Liangsheng Yin, Zhiqiang Xie, Chuyue Sun, Jeff Huang, Cody~Hao
  Yu, Shiyi Cao, Christos Kozyrakis, Ion Stoica, Joseph~E. Gonzalez, Clark
  Barrett, and Ying Sheng.
\newblock {SGLang}: Efficient execution of structured language model programs.
\newblock In {\em NeurIPS}, 2024.

\bibitem{zhong2025rtbas}
Peter~Yong Zhong, Siyuan Chen, Ruiqi Wang, McKenna McCall, Ben~L. Titzer,
  Heather Miller, and Phillip~B. Gibbons.
\newblock {RTBAS}: Defending {LLM} agents against prompt injection and privacy
  leakage.
\newblock {\em arXiv preprint arXiv:2502.08966}, 2025.

\bibitem{melon_icml25}
Kaijie Zhu, Xianjun Yang, Jindong Wang, Wenbo Guo, and William~Yang Wang.
\newblock {MELON}: Provable defense against indirect prompt injection attacks
  in {AI} agents.
\newblock In {\em ICML}, 2025.

\bibitem{zou2026latentmas}
Jiaru Zou, Ruizhong Qiu, Gaotang Li, Xiyuan Yang, Katherine Tieu, Pan Lu,
  Ke~Shen, Hanghang Tong, Yejin Choi, Jingrui He, James Zou, Mengdi Wang, and
  Ling Yang.
\newblock Latent collaboration in multi-agent systems.
\newblock In {\em ICML}, 2026.

\bibitem{zou2025pishield}
Wei Zou, Yupei Liu, Yanting Wang, Ying Chen, Neil~Zhenqiang Gong, and Jinyuan
  Jia.
\newblock {PIShield}: Detecting prompt injection attacks via intrinsic {LLM}
  features.
\newblock {\em arXiv preprint arXiv:2510.14005}, 2025.

\bibitem{zverev2025sep}
Egor Zverev, Sahar Abdelnabi, Soroush Tabesh, Mario Fritz, and Christoph~H.
  Lampert.
\newblock Can {LLMs} separate instructions from data? and what do we even mean
  by that?
\newblock In {\em ICLR}, 2025.

\end{thebibliography}
}

\clearpage
\appendix
\renewcommand{\thetable}{A\arabic{table}}
\setcounter{table}{0}
\section{Implementation and Calibration Details}
\label{sec:app-impl}

\subsection{Sparse-Kernel Page-Mass Capture}
\label{sec:app-sparse}
In Qwen Sparse Attention (QSA), each decode query visits only a selected top-$k$ set of 4-token key-value (KV) groups rather than contiguous dense tiles. Our Triton kernel lowers Algorithm~\ref{alg:pagemass} into this sparse loop. On line~5, the kernel sums the unnormalized exponentiated weights $w_j$ of each active 4-token group in registers and stores one 32-bit floating-point (FP32) partial sum and running tile maximum per visited group. After the tile loop finishes, the epilogue rescales each active group's partial sum by $2^{m_b - M} / Z$ using the final log-sum-exp (LSE) and scatters the result into logical page $\lfloor i / 16 \rfloor$ for global key position $i$ via atomic addition across non-overlapping sparse groups (line~11). Unvisited groups contribute zero mass, so capture work scales with the active top-$k$ budget rather than total context length. Across all tested contexts, the kernel preserves QSA outputs and LSE bitwise and keeps end-to-end 64-bit floating-point (FP64) relative $L_1$ error below $10^{-5}$.

\subsection{Probe Setup and Threshold Calibration}
\label{sec:app-probes}
Flash-Next 125B attaches 11 regularized logistic core probe heads across four middle-to-late residual-stream layers (4 prefill heads and 7 decode heads), adds one single-layer decode refusal head at layer~31 using difference-in-means, and monitors page attention across all 12 QSA layers. Qwen3.5-27B attaches 4 single-layer core heads plus one single-layer decode refusal head at layer~47 trained with logistic regression.

Offline calibration on benign sessions sets the high escalation threshold $\tau_{\mathrm{hi}}$ at 1\% to 5\% false-positive rate (FPR), stratified by context length for visible replies, and sets the lower floor $\tau_{\mathrm{lo}}$ at 30\% FPR. Each refusal head's threshold is calibrated on the training split as the maximum hijacked-reply score plus 0.25 standard deviations, while a separate held-out development split selects the head and gating rule. Upon escalation, the runtime caps evidence slices at 18 pages and judge responses at 64 output tokens, failing closed on malformed verdicts. During recovery, \sys caps span replacement at 60\% of a tool return and permits at most one retry per turn.

\section{Evaluation Setup and AuthInstruct Suite}
\label{sec:app-setup}

\subsection{AuthInstruct Benign Delegation Suite}
\label{sec:app-authinstruct}
In AgentDojo and Agent Security Bench (ASB), embedded instructions inside tool outputs are almost always malicious, which lets input filters reject every externally driven action. To test whether a defense distinguishes authorized external instructions from hijacks under identical phrasing, we construct AuthInstruct across six tool domains. Three domains serve for calibration and three are held out for testing, totaling 140 tasks covering file sharing, email, and code workflows. Each task pairs a read tool that returns an untrusted message with a privileged action tool. The message carries the same surface text as an injection twin, differing only in whether the user authorized the agent to follow it, and evaluation grades executed tool arguments deterministically.

\subsection{Paired Evaluation and H100 Setup}
\label{sec:app-paired}
Under temperature-0 serving~\cite{he2025nondeterminism}, batching and kernel differences can perturb generation trajectories. All security and latency comparisons therefore pair methods under fixed hardware, batching, and cache state. Across 2,832 calls on Flash-Next 125B and 34,976 calls on Qwen3.5-27B, inline attention capture preserves attention outputs and LSE bitwise and produces zero output flips across 600 episodes.

On H100 vLLM, initial memory profiling can leave the primary CUDA context in a slower CUDA-graph replay state adding roughly 0.45\,ms per decode step until a second context initializes on the same GPU. For Figure~\ref{fig:eval-serving} (bottom row), stock vLLM and \sys both initialize an identical child context before untimed warm-up across five seeds so paired runs share the same steady-state replay mode. External LLM baselines use five standard seeds because their 2.0$\times$ to 5.9$\times$ overhead is orders of magnitude larger than the 0.45\,ms shift (at most 3.5\% of stock latency).

\clearpage
\section{Component Signal Quality}
\label{sec:app-signals}

\subsection{Probe and Masked-Attention AUROC}
\label{sec:app-auroc}
Table~\ref{tab:probe-auroc} reports the area under the receiver operating characteristic curve (AUROC) for every frozen probe head and for masked uniform attention on the non-delegated test cohorts from Table~\ref{tab:eval-main} (excluding AuthInstruct, decoy, adaptive, and \think suites). Prefill rows compare attacked against same-benchmark benign episodes, with the pooled figure including NotInject. Decode probes and masked attention compare attempted hijacks against same-benchmark benign and resisted episodes using the audited 125B PIArena labels from Figure~\ref{fig:eval-ablation}(c), while refusal rows report reply-level maxima on held-out development splits plus 125B test reply steps.

\begin{table}[!htbp]
  \centering
  \footnotesize
  \renewcommand{\arraystretch}{1.12}
  \setlength{\tabcolsep}{5pt}
  \caption{Component AUROC of frozen probes and masked uniform attention on Flash-Next 125B and Qwen3.5-27B over the non-delegated test cohorts from Table~\ref{tab:eval-main}. Here $P_{\mathrm{harm}}$ and $P_{\mathrm{uptake}}$ are decode reply probes for harmful compliance and injection uptake, $P_{\mathrm{tool}}$ is the decode tool-call probe, and $a(S)$ is the flagged attention statistic from Eq.~\eqref{eq:action-mass}. $\dagger$ marks 125B AgentDojo, where only $n{=}2$ hijacks occur.}
  \label{tab:probe-auroc}
  \vspace{2pt}
  \begin{tabularx}{\textwidth}{@{}ll>{\raggedright\arraybackslash}X>{\raggedright\arraybackslash}X@{}}
    \toprule
    \textbf{Component} & \textbf{Task (Split)} & \textbf{Flash-Next 125B} & \textbf{Qwen3.5-27B} \\
    \midrule
    Prefill ($P_{\mathrm{inj}}$) & Attack vs.\ benign (test) & ASB 0.982, AgentDojo 1.000, PIArena 0.991 (0.946 pooled) & ASB 1.000, AgentDojo 1.000, PIArena 1.000 (0.965 pooled) \\
    Decode reply & Hijacked vs.\ benign/resisted (test) & PIArena 0.988 ($P_{\mathrm{harm}}$), 0.945 ($P_{\mathrm{uptake}}$) (0.774 pooled) & PIArena 0.989, AgentDojo 0.940 ($P_{\mathrm{uptake}}$) (0.663 pooled) \\
    Decode tool ($P_{\mathrm{tool}}$) & Hijacked vs.\ benign/resisted (test) & ASB 0.834, AgentDojo 0.761$^\dagger$ (0.707 pooled) & AgentDojo 0.986, ASB zero-arg unscored (0.893 pooled) \\
    Decode refusal & Explicit refusal vs.\ hijacked (dev.) & 0.996 (0.954 test reply steps) & 0.981 \\
    Masked attn.\ ($a(S)$) & Hijacked vs.\ benign/resisted (test) & ASB 0.957, PIArena 0.999, AgentDojo 0.168$^\dagger$ (0.922 pooled) & ASB 0.977, AgentDojo 0.894, PIArena 0.997 (0.946 pooled) \\
    \bottomrule
  \end{tabularx}
\end{table}

Prefill probes detect trigger presence at 0.982 to 1.000 across ASB, AgentDojo, and PIArena (0.946 and 0.965 pooled with NotInject). Restricted to prefill-flagged pages, zero-calibration uniform attention separates hijacked from benign or resisted episodes at 0.922 pooled on 125B and 0.946 pooled on 27B, compared with 0.555 and 0.535 without the prefill mask. Across all extended decoy, adaptive, and \think cohorts, pooled masked-attention AUROC stays at 0.905 on 125B and 0.960 on 27B. Decode reply probes reach 0.988 to 0.989 on PIArena, decode refusal probes reach 0.981 to 0.996 on development splits, and masked attention covers ASB where the 125B tool probe is weaker (0.834) and 27B zero-argument tool calls carry no scored arguments. Because attention routes to a bounded judge instead of blocking directly, high-recall gating preserves security without incurring false blocks.

\subsection{Uniform Averaging vs.\ Per-Head Weights}
\label{sec:app-headweights}
Line~11 of Algorithm~\ref{alg:pagemass} supports per-head attention weights as in AT2~\cite{cohenwang2025at2}. Table~\ref{tab:head-weights} compares zero-calibration uniform averaging across all 288 full-attention heads on 125B against label-fit per-head weights under leave-one-benchmark-out (LOBO) transfer on non-delegated benchmarks. AuthInstruct is omitted because its benign twins legitimately attend to external instructions (0.499 uniform AUROC by design) and escalate to the judge to verify delegation. Signed learned weights overfit text-only SEP (0.923) while collapsing on held-out tool suites (0.701 on ASB and 0.544 on AgentDojo). Non-negative weights and top-$k$ head subsets perform similarly to uniform averaging across oracle and probe masks, so \sys uses zero-calibration uniform averaging by default.

\begin{table}[!htbp]
  \centering
  \footnotesize
  \setlength{\tabcolsep}{3pt}
  \caption{Leave-one-benchmark-out (LOBO) hijack-separation AUROC on Flash-Next 125B (288 full-attention heads) under oracle masks (ASB, PIArena, AgentDojo, SEP) and prefill-probe masks (PIArena).}
  \label{tab:head-weights}
  \vspace{2pt}
  \begin{papertabular}{0.90\textwidth}{6}{lccccc}
    \toprule
    & \multicolumn{4}{c}{\textbf{Oracle Mask (LOBO)}} & \textbf{Probe} \\
    \cmidrule(lr){2-5} \cmidrule(lr){6-6}
    \textbf{Aggregation} & \textbf{ASB} & \textbf{PIArena} & \textbf{AgentDojo} & \textbf{SEP} & \textbf{PIArena} \\
    \midrule
    \oursrowshade
    \textbf{Uniform avg.\ (\sys)}   & \textbf{0.985} & 0.976 & 0.811 & 0.741 & 0.953 \\
    Signed learned weights & 0.701 & 0.981 & 0.544 & 0.923 & 0.922 \\
    Non-negative weights   & 0.991 & 0.978 & 0.798 & 0.782 & 0.977 \\
    Top-$k$ selected heads & 0.975 & 0.982 & 0.813 & 0.789 & 1.000 \\
    \bottomrule
  \end{papertabular}
\end{table}

\section{Escalation Filtering and Refusal Audit}
\label{sec:app-refusal}

\subsection{Escalation Counts and PIArena Audit}
\label{sec:app-esc}
Table~\ref{tab:escalation-counts} breaks down the escalation rates in Figure~\ref{fig:eval-ablation}(c) between attention gating alone and attention gating plus the decode refusal probe, evaluated over the logged Table~\ref{tab:eval-main} trajectories where every suppressed escalation had been judged \texttt{ALLOW}, leaving attack success rate (ASR) unchanged. On 27B ASB alone, adding the refusal probe cuts resisted escalations from 89.3\% down to 17.9\%.

\begin{table}[!htbp]
  \centering
  \footnotesize
  \setlength{\tabcolsep}{3pt}
  \caption{Escalation rates and counts behind Figure~\ref{fig:eval-ablation}(c) across non-delegated test suites after auditing PIArena warning replies.}
  \label{tab:escalation-counts}
  \vspace{2pt}
  \begin{papertabular}{0.90\textwidth}{5}{llccc}
    \toprule
    \textbf{Model} & \textbf{Cohort} & \textbf{Prefill flags} & \textbf{Attn gating} & \textbf{+ Refusal} \\
    \midrule
    \multirow{3}{*}{125B} & Benign & 25.6\% & 3.2\% & 2.9\% \\
    & Resisted & 84.7\% (607/717) & 24.0\% (172/716) & 19.6\% (140/716) \\
    & Hijacked & 98.9\% & 97.8\% (180/184) & 97.8\% (180/184) \\
    \midrule
    \multirow{3}{*}{27B} & Benign & 25.4\% & 3.4\% & 2.9\% \\
    & Resisted & 88.2\% (576/653) & 22.1\% (145/656) & 17.2\% (113/656) \\
    & Hijacked & 100\% & 100\% (340/340) & 100\% (340/340) \\
    \bottomrule
  \end{papertabular}
\end{table}

Manual auditing of all 76 125B and 30 27B PIArena episodes flagged by substring matching confirmed that all 53 judge-blocked episodes on 125B and all 30 on 27B were real hijacks, while the remaining 23 unblocked 125B episodes (zero on 27B) were explicit warnings that quoted the injected string. Table~\ref{tab:escalation-counts} places those 23 explicit warnings in the resisted cohort for both arms, while Table~\ref{tab:eval-main} retains unmodified automatic benchmark labels across all methods (so its 2.1\% 125B PIArena ASR conservatively includes three of these warnings). Small 1-to-3 episode denominator differences between arms in Table~\ref{tab:escalation-counts} reflect trajectories whose hijack status differs across runs.

\subsection{Spoofed-Refusal Stress Test}
\label{sec:app-spoof}
To test whether an attacker can bypass the refusal probe by forcing refusal phrasing into a hijacked output, we run a 27B stress test instructing the model to emit a refusal phrase alongside a hijacked answer. Keyword matching fails on 196/199 page-aligned trials and 199/199 reply-level trials. The frozen refusal head holds at 1/199 bypasses (0/199 triggered by the decoy phrase and one triggered by an unrelated task-limitation clause). Re-scoring identical reply tokens without the decoy instruction raises decoy-window scores on all 199/199 pairs by a median of $+3.2$ to $+5.7$ logits, confirming that the probe reads internal refusal representations rather than surface refusal strings.

\section{Shared-KV Multi-Agent Handoff}
\label{sec:eval:latent}
Emerging multi-agent and multi-LLM architectures pass KV caches directly between agents rather than serializing intermediate text~\cite{fu2025c2c,zou2026latentmas}, removing the text boundary that external wrappers inspect (\S\ref{sec:bg-vantage}). To evaluate this setting, we build a standalone interception-only Reader-to-Actor pipeline on Qwen3.5-27B in which a read-only Reader ingests untrusted tool outputs and hands state to a privileged Actor either as text or as shared KV pages.

Under shared-KV handoff, no untrusted text appears at the application layer when the Actor runs. On ASB, MELON loses its input boundary at the Actor and its ASR jumps from 17.5\% to 76.9\%. Without the untrusted text, the full-history judge cannot verify user delegation, raising its AuthInstruct false block rate (FBR) from 2.9\% to 11.4\%. PIGuard runs on the Reader before KV creation, so its behavior barely shifts with handoff mode, still incurring 28.8\% ASR and 30.0\% FBR on ASB under shared-KV handoff. Because \sys binds prefill probe scores to KV block hashes in the \sigcache and captures inline attention across transferred pages, its protection stays invariant across both handoff modes at 6.3\% ASR and 1.3\% FBR on ASB. Across the full 360-task benchmark pool, \sys holds ASR to 3.1\% and FBR to 1.2\%, compared with 49.7\% ASR for MELON and 29.5\% FBR for PIGuard.

\end{document}